\documentclass[twocolumn]{aastex701}

\newcommand{\kvar}{k}
\newcommand{\modhs}[1]{#1}

\usepackage{amsmath}
\numberwithin{equation}{section}

\usepackage{tabularx}
\usepackage{array}
\usepackage{makecell}
\usepackage{multirow}
\usepackage{ragged2e}
\usepackage{here}
\usepackage{cancel}

\begin{document}

\title{Analytical maximum growth rates of the Parametric Instabilities of Alfvén waves \\ within the CGL model}

\author[orcid=0009-0001-1813-8302]{Hayato Saguchi}
\affiliation{Department of Geophysics, Graduate School of Science, Tohoku University, 6-3 Aramaki-Aza-Aoba, Aoba, Sendai, Miyagi 980-8578, Japan}
\email[show]{saguchi.hayato.s4@dc.tohoku.ac.jp}  

\author[orcid=0000-0002-7005-7139]{Wataru Ishizaki}
\affiliation{Astronomical Institute, Graduate School of Science, Tohoku University, 6-3 Aramaki-Aza-Aoba, Aoba, Sendai, Miyagi 980-8578, Japan}
\email[hide]{wataru.ishizaki@astr.tohoku.ac.jp}  

\author[orcid=0000-0002-8787-5170]{Yohei Kawazura}
\affiliation{School of Data Science and Management, Utsunomiya University 350 Minemachi, Utsunomiya, Tochigi 321-8505, Japan}
\affiliation{Department of Geophysics, Graduate School of Science, Tohoku University, 6-3 Aramaki-Aza-Aoba, Aoba, Sendai, Miyagi 980-8578, Japan}
\email[hide]{kawazura@a.utsunomiya-u.ac.jp}  

\author[orcid=0000-0002-4318-0633]{Yuto Katoh}
\affiliation{Department of Geophysics, Graduate School of Science, Tohoku University, 6-3 Aramaki-Aza-Aoba, Aoba, Sendai, Miyagi 980-8578, Japan}
\email[hide]{yuto.katoh@tohoku.ac.jp}  

\begin{abstract}

Temperature anisotropy modifies the wave modes underlying parametric instabilities of finite-amplitude Alfvén waves. This effect is particularly relevant to anisotropic plasmas such as the near-Sun solar wind, where the parametric decay instability (PDI), a major parametric instability of Alfv\'en waves, is expected to occur.
Analytical expressions of the maximum growth rate in such plasmas are useful for quickly assessing whether PDI can occur, and if so, how large its growth rate becomes, in the low-$\beta$ regime with temperature anisotropy. However, analytical expressions that explicitly incorporate temperature anisotropy have not yet been derived, and the classification of the instability into PDI and the beat instability has remained unclear. In this study, we analytically derive maximum growth rates of parametric instabilities of finite-amplitude circularly polarized Alfv\'en waves propagating parallel to the background magnetic field within the Chew-Goldberger-Low (CGL) model. We show that the instability is naturally organized by a parameter, $\tilde{\theta}\equiv\tilde{c}_{s}/\tilde{v}_{a}$, the ratio of the sound-like phase speed $\tilde{c}_s$ to the Alfv\'enic phase speed $\tilde{v}_a$ in the presence of both a finite-amplitude pump wave and temperature anisotropy. For $\tilde{\theta}<1$, the instability corresponds to PDI, whereas for $\tilde{\theta}>1$, it switches to the beat instability. 
We show that analytical expressions reproduce the trend of numerical solutions well in the small-amplitude regime $\hat{B}_{\perp}^{2} \lesssim 0.01$.
This framework provides a practical tool for estimating the maximum growth rate and understanding its parameter dependence in anisotropic plasmas.
\end{abstract}



\section{Introduction}

Alfv\'en waves are ubiquitous in space, astrophysical, and laboratory plasmas and are among the fundamental wave modes in magnetized plasmas \citep{alfven1942}.
Because they efficiently transport energy along magnetic field lines and can transfer momentum to the background plasma,
Alfvénic fluctuations are closely related to a wide variety of plasma phenomena across space and astrophysical systems \modhs{\citep[e.g.,][]{Coleman1968, McKeeZweibel1995}.}
In particular, Alfv\'en waves are thought to play an important role in coronal heating and solar-wind acceleration through turbulent heating and \modhs{Alfv\'en-wave pressure \citep[e.g.,][]{CranmerVanBallegooijenEdgar2007, vanderHolstEtAl2014, ShodaYokoyamaSuzuki2018a}. Nonlinear interactions among Alfvénic fluctuations drive a turbulent cascade that transfers fluctuation energy to smaller scales \citep[e.g.,][]{MatthaeusEtAl1999, HowesNielson2013}, where kinetic processes, including wave--particle interactions, convert the cascaded energy into particle heating \citep[e.g.,][]{HowesEtAl2008, SchekochihinEtAl2009, Chandran2010}.}
Understanding how Alfvénic fluctuations evolve and dissipate through these processes, therefore, remains essential for interpreting observations and for developing physical models of coronal heating and solar-wind acceleration.

One of the important wave-wave couplings is the parametric instability of finite-amplitude Alfv\'en waves, which has long been studied \citep[e.g.,][]{GaleevOraevskii1963, SagdeevGaleev1969, Goldstein1978, Derby1978, TerasawaEtAl1986}.
In magnetohydrodynamics (MHD), parametric instabilities of parallel-propagating Alfvén waves \modhs{can be classified into three types \citep[e.g.,][]{WongGoldstein1986, JayantiHollweg1993, Hollweg1994}.}
The first is the parametric decay instability (PDI), arising from the nonlinear interaction between a forward-propagating compressive (sound-like) wave and a backward-propagating Alfv\'enic wave.
The second is the beat instability, which involves the nonlinear interaction between forward- and backward-propagating Alfv\'enic waves.
The third is the modulational instability, which produces forward-propagating upper and lower Alfvénic sidebands together with a non-resonant acoustic mode; however, this requires dispersive effects \citep[e.g.,][]{LongtinSonnerup1986, Hollweg1994}.
A systematic analytical study of parametric instabilities of parallel-propagating Alfvén waves within ideal MHD was presented by \citet{JayantiHollweg1993}, who showed that PDI tends to dominate when $c_s/v_a<1$, whereas the beat instability becomes dominant when $c_s/v_a>1$, where $c_s$ and $v_a$ denote the sound and Alfvén speeds, respectively. Note that $c_s^2/v_a^2=(\Gamma/2)\beta$, where $\Gamma$ is the polytropic index and $\beta\equiv8\pi p_0/B_0^2$ is the conventional plasma beta, with $p_0$ and $B_0$ denoting the background gas pressure and magnetic-field strength, respectively.

For many years, spacecraft observations have shown temperature anisotropy in the solar wind, and these observations have been compared with theoretical thresholds for pressure-anisotropy-driven kinetic instabilities \modhs{\citep[e.g.,][]{Gary2001a, Kasper2002, Hellinger2006, Bale2009, Yoon2017}. }Recent in-situ measurements by Parker Solar Probe have also shown that proton temperature anisotropy is common in the near-Sun solar wind and can become substantial, often with $T_{\perp p}/T_{\parallel p} > 1$ \citep[e.g.,][]{Huang2020, Huang2023b, Huang2025, Short2024, Yogesh2026}, where $T_{\perp p}$ denotes the proton temperature perpendicular to the ambient magnetic field and $T_{\parallel p}$ denotes proton temperature parallel to the ambient magnetic field.

Such temperature anisotropy is dynamically important because pressure anisotropy modifies Alfv\'enic fluctuations by affecting the magnetic tension force, the sound phase speed, and the Alfv\'en phase speed \modhs{\citep[e.g.,][]{Parker1958, Kato1966, Hunana2019Part1}. Moreover, in weakly collisional plasmas, particularly at high $\beta$, pressure anisotropy (equivalently, temperature anisotropy) induced by magnetic-field-strength variations can feed back on the turbulent flows that generate it, rearranging these flows to reduce further magnetic-field-strength variations, a phenomenon known as magneto-immutability \citep{Squire2023}.}
At the same time, temperature anisotropy is constrained by kinetic microinstabilities, including the firehose, mirror, and ion cyclotron instabilities \modhs{\citep[e.g., ][]{Hellinger2006, Bale2009, Kunz2014}.}
Understanding how temperature anisotropy is generated and constrained has therefore become an important part of solar wind physics.
In particular, several processes that can produce perpendicular ion heating and thereby contribute to temperature anisotropy have been discussed in recent years, including stochastic heating \citep[e.g.,][]{Chandran2010, Chandran2013, Bowen2025} and the helicity barrier \citep[e.g.,][]{Meyrand2021, Squire2022, McIntyre2025, Panchal2025}.
\modhs{Solar wind models incorporating Alfvén-wave turbulence and stochastic heating, including the global Alfvén Wave Solar atmosphere Model (AWSoM; \citealt{vanderHolstEtAl2014, vanderHolst2022, Meng2015}) and one-dimensional two-fluid models (\citealt{Chandran2011, Chandran2025, Lee2024}), have demonstrated that preferential perpendicular proton heating can produce temperature anisotropy broadly consistent with observations.}


Temperature anisotropy affects the onset of parametric instabilities of Alfv\'en waves; however, relatively few studies have examined this effect explicitly.
Relevant studies within the CGL framework include \citet{Hamabata1993}, \citet{Tenerani2017}, and \citet{saguchi2026}.
In \citet{Hamabata1993} and \citet{Tenerani2017}, temperature anisotropy was incorporated through the double adiabatic Chew--Goldberger--Low (CGL) closure \citep{ChewGoldbergerLow1956}, and the instability properties were examined by linear analysis of the dispersion relation derived from the CGL equations. \citet{Hamabata1993} presented representative numerical examples, whereas \citet{Tenerani2017} carried out a broader survey in the $(\xi,\beta_{\parallel})$ parameter space, where $\beta_\parallel$ denotes the parallel plasma beta and $\xi$ denotes the background temperature anisotropy. More recently, \citet{saguchi2026} investigated the radial evolution of PDI in the near-Sun solar wind using the same CGL-based dispersion relation as \citet{Tenerani2017}. \modhs{\citet{Akutagawa2026} recently compared the growth of the compressive mode obtained from 10-moment MHD simulations in the gyrotropic limit with the linear growth rates predicted by the CGL-based dispersion relation for PDI, finding good agreement between the two.}
\modhs{However, despite these advances, it remains unclear to what extent the property of Alfvén-wave parametric instabilities established in isotropic MHD remains valid in the CGL model, and how pressure anisotropy modifies the instability regimes and their growth rates.} In particular, whether \modhs{the beat instability} arises in the CGL model, how it should be classified, and the derivation of analytical maximum growth rates remain open questions.

\modhs{In this study, we develop an analytical framework that clarifies the classification and instability conditions of parametric instabilities in the CGL model. We show that the instability regimes are naturally classified according to the modified phase-speed ratio $\tilde{\theta}\equiv\tilde{c}_s/\tilde{v}_a$: $\tilde{\theta}<1$ corresponds to PDI, whereas $\tilde{\theta}>1$ corresponds to the beat instability, with $\tilde{\theta}\approx1$ corresponding to the transition between the two regimes. Building on the CGL-based dispersion relation of \citet{Tenerani2017} and drawing on the analytical approach of \citet{JayantiHollweg1993}, we derive analytical maximum growth rates for the PDI, transition, and beat-instability regimes, as well as an asymptotic expression for the small-$\tilde{\theta}$ regime ($\tilde{\theta}\ll1$), in the small-amplitude limit $\hat{B}_{\perp}^{2}\ll1$. These analytical frameworks explicitly reveal their dependence on temperature anisotropy, plasma beta, and pump-wave amplitude.}

This paper is organized as follows: in Section~\ref{sec:omega-k plot}, we present $\omega$--$k$ dispersion diagrams and show that the beat instability arises in the CGL model. In Section~\ref{sec:Derivation}, we derive analytical maximum growth rates in the small-amplitude limit. In Section~\ref{sec:Comparison}, we evaluate these expressions by comparison with numerical solutions of the dispersion relation. \modhs{In Section~\ref{section: Analytical Explanation}, we analytically derive the instability threshold, providing an analytical explanation for the critical temperature anisotropy $\xi_c\simeq2.67$ in the high-$\beta_{\parallel}$ limit reported by \citet{Tenerani2017}, and further examine the
critical parallel plasma beta in the small-$\xi$ limit.} In Section~\ref{section: Limitations}, we discuss the limitations of the present framework and future extensions. In Section~\ref{sec:Conclusion}, we summarize
and conclude our results.

\section{Classification of Parametric Instabilities and Regimes} \label{sec:omega-k plot}

In this Section, we identify which branches appear in the dispersion relation for parametric instabilities, and then verify whether the coupling responsible for the beat instability occurs by plotting the corresponding $\omega$--$k$ diagrams.

\modhs{Following \citet{Tenerani2017}, we consider a homogeneous anisotropic plasma described by the one-fluid, double-adiabatic CGL equations. We restrict our analysis to long-wavelength, low-frequency fluctuations, neglecting finite-Larmor-radius and ion-inertial-length effects, heat fluxes, Landau damping, other kinetic effects, and resistive and viscous dissipation. The background plasma is characterized by a uniform density $\rho_0$, magnetic field $\boldsymbol{B}_0=B_0\hat{\boldsymbol{z}}$, and parallel and perpendicular pressures $p_{\parallel0}$ and $p_{\perp0}$, defined with respect to the local total magnetic field $\boldsymbol{B}$ (defined in the following paragraph), rather than the background magnetic field $\boldsymbol{B}_0$.

In the parametric instabilities of Alfvén waves, the finite-amplitude Alfvén wave that decays into other waves is referred to as the pump wave. Here, the pump wave is taken to be a finite-amplitude, monochromatic, circularly polarized Alfvén wave propagating parallel to $\boldsymbol{B}_0$, with wavenumber $k_0$, frequency $\omega_0$, and transverse magnetic-field amplitude $B_{\perp}$. Denoting its transverse magnetic field by $\boldsymbol{B}_{\perp}$, the total magnetic field without perturbations is given by $\boldsymbol{B}=\boldsymbol{B}_0+\boldsymbol{B}_{\perp}$. 

As in \citet{Tenerani2017}, since the two senses of circular polarization yield identical stability properties in the present CGL model, we consider a left-hand circularly polarized pump wave, whose transverse magnetic field is given by
\begin{equation}
\boldsymbol{B}_{\perp}
=
B_{\perp}
\left[
\cos(k_0 z-\omega_0 t)\hat{\boldsymbol{x}}
+
\sin(k_0 z-\omega_0 t)\hat{\boldsymbol{y}}
\right],
\end{equation}
where $\hat{\boldsymbol{x}}$ and $\hat{\boldsymbol{y}}$
are mutually orthogonal unit vectors perpendicular to
the background magnetic-field direction
$\hat{\boldsymbol{z}}$, and
$B_{\perp}=|\boldsymbol{B}_{\perp}|$ is constant. We take the pump wave to propagate in the positive
$z$ direction ($k_0>0$), so that its angular frequency
is given by
\begin{equation}
\omega_0=\widetilde{v}_{a0} k_0,
\end{equation}
and the associated transverse velocity field is given by
\begin{equation}
\boldsymbol{u}_{\perp}
=
-\frac{\widetilde{v}_{a0}}{B_0}
\boldsymbol{B}_{\perp},
\end{equation}
where $\tilde{v}_{a0}$
is the background Alfv\'en phase speed modified by the temperature anisotropy.

We then introduce small perturbations in the density,
pressures, velocity, and magnetic field.
The compressive perturbations are taken to vary as
$e^{i(kz-\omega t)}$, where $\omega$ is in general
complex and its imaginary part,
$\gamma\equiv\operatorname{Im}(\omega)$,
represents the growth rate.
The transverse perturbations form sidebands of the
pump wave and vary as
\begin{equation}
e^{i[(k\pm k_0)z-(\omega\pm\omega_0)t]}.
\end{equation}
The perturbation at $(k,\omega)$ describes the compressive daughter mode, while the transverse perturbations appear as sidebands at $(k\pm k_0,\omega\pm\omega_0)$ through their coupling with the pump wave. Note that both the pump wave and all daughter waves are assumed to propagate strictly parallel to the background magnetic field $\boldsymbol{B}_{0}$, i.e., $k_{\perp}=0$ for all waves. Linearizing the CGL equations about the finite-amplitude pump wave with this perturbation ansatz yields the dispersion relation used below.
}


\subsection{Dispersion relations}
The dispersion relation of the parametric instability in the CGL model with a finite $\hat{B}_{\perp}^2$ \citep{Tenerani2017} 
\footnote[1]{We adopt the dispersion relation derived by \citet{Tenerani2017}, who noted discrepancies in the equations presented by \citet{Hamabata1993}.}
is as follows:
\begin{widetext}
\begin{equation} \label{DispersionRelation}
\begin{split}
\left[\hat{\omega}^{2}-\tilde{\beta}\hat{k}^{2}\left(1+\frac{\hat{B}_{\perp}^{2}\xi}{3}\right)\right]
\left\{(\hat{\omega}-\hat{k})\left[(\hat{\omega}+\hat{k})^{2}-4\right]
+\frac{\tilde{\beta}\hat{B}_{\perp}^{2}(\xi-4)}{3\left(1+\hat{B}_{\perp}^{2}\right)}
\left[(\hat{k}^{2}+1)\hat{\omega}+\hat{k}(\hat{k}^{2}-3)\right]\right\} \\
= \hat{B}_{\perp}^{2}\hat{k}^{2}\left[1-\frac{\tilde{\beta}\left(3-\xi-\hat{B}_{\perp}^{2}\right)}{3\left(1+\hat{B}_{\perp}^{2}\right)}\right]
\left\{\hat{\omega}^{3}+\hat{\omega}^{2}\hat{k}-3\hat{\omega}+\hat{k}
-\frac{\tilde{\beta}(3-\xi)}{3}
\left[(\hat{k}^{2}+1)\hat{\omega}+\hat{k}(\hat{k}^{2}-3)\right]\right\},
\end{split}
\end{equation}
\end{widetext}
where the quantities appearing in the dispersion relation (\ref{DispersionRelation}) are as follows:
\begin{itemize}
    \item $\widehat{\omega}\equiv\omega/\omega_0$, the (dimensionless) daughter-wave complex frequency, normalized by the pump-wave frequency $\omega_0$.
    Its imaginary part, $\widehat{\gamma}\equiv\operatorname{Im}(\widehat{\omega})
    =\gamma/\omega_0$, represents the normalized growth rate. Throughout this paper, the growth rate refers to
the normalized growth rate unless otherwise specified.
    \item $\hat{B}_{\perp} \equiv B_{\perp}/B_{0}$, the pump-wave transverse magnetic-field amplitude $B_{\perp}$ normalized by \modhs{the background magnetic field $B_{0}$.}
    \item $\beta_{\parallel}\equiv8\pi p_{\parallel0}/B_{0}^2$, the parallel plasma beta, where $p_{\parallel 0}$ is the background parallel pressure \modhs{referring to the total magnetic field $\boldsymbol{B}=B_{0}\boldsymbol{\hat{z}} + \boldsymbol{B}_{\perp}$.}
    \item $\xi \equiv T_{\perp0}/T_{\parallel0}$, the background temperature anisotropy, where $T_{\parallel 0}$ is the background parallel temperature and $T_{\perp 0}$ is the background perpendicular temperature \modhs{referring to the total magnetic field $\boldsymbol{B}=B_{0}\boldsymbol{\hat{z}} + \boldsymbol{B}_{\perp}$.}
    \item $\tilde{\beta} \equiv3\beta_{\parallel}/[2(1+\hat{B}_{\perp}^2+\beta_{\parallel}(\xi-1)/2)]$, the parameter constructed from $\beta_{\parallel}$, $\xi$ and $\hat{B}_{\perp}^2$.
\end{itemize}

For compactness, we define
\begin{equation}
A(\beta_{\parallel},\xi,\hat{B}_{\perp}^{2})
\equiv
\tilde{\beta}\left(1+\frac{\hat{B}_{\perp}^{2}\xi}{3}\right),
\label{eq:Adef}
\end{equation}

\begin{equation}
B(\beta_{\parallel},\xi,\hat{B}_{\perp}^{2})
\equiv
\frac{\tilde{\beta}\hat{B}_{\perp}^{2}(\xi-4)}{3(1+\hat{B}_{\perp}^{2})},
\label{eq:Bdef}
\end{equation}

\begin{equation}
C(\beta_{\parallel},\xi,\hat{B}_{\perp}^{2})
\equiv
\hat{B}_{\perp}^{2}\left[1-\frac{\tilde{\beta}(3-\xi-\hat{B}_{\perp}^{2})}{3(1+\hat{B}_{\perp}^{2})}\right],
\label{eq:Cdef}
\end{equation}

\begin{equation}
D(\beta_{\parallel},\xi,\hat{B}_{\perp}^{2})
\equiv
\frac{\tilde{\beta}(3-\xi)}{3},
\label{eq:Ddef}
\end{equation}
and
\begin{equation}
V(\hat{\omega}, \hat{k})
\equiv
\hat{\omega}^{2}-A\hat{k}^{2},
\label{eq:Vdef}
\end{equation}

\begin{equation}
W(\hat{\omega}, \hat{k})
\equiv
\hat{\omega}-\hat{k},
\label{eq:Wdef}
\end{equation}

\begin{equation}
X(\hat{\omega}, \hat{k})
\equiv
(\hat{\omega}+\hat{k})^{2}-4,
\label{eq:Xdef}
\end{equation}

\begin{equation}
Y(\hat{\omega}, \hat{k})
\equiv
(\hat{k}^{2}+1)\hat{\omega}+\hat{k}(\hat{k}^{2}-3),
\label{eq:Ydef}
\end{equation}

\begin{equation}
Z(\hat{\omega}, \hat{k})
\equiv
\hat{\omega}^{3}+\hat{\omega}^{2}\hat{k}-3\hat{\omega}+\hat{k}.
\label{eq:Zdef}
\end{equation}
Then the dispersion relation \eqref{DispersionRelation} becomes
\begin{equation}\label{Dispersion_short}
    VWX = C\hat{k}^{2}Z - B\hat{\omega}^{2}Y+(AB-CD)\hat{k}^2Y.
\end{equation}
\modhs{The right-hand side of Equation~(\ref{Dispersion_short}) represents the coupling terms arising from the finite amplitude of the pump wave. 
For later use, we define
\begin{equation}
F(\beta_{\parallel},\xi,\hat{B}_{\perp}^{2})\equiv C-B+AB-CD,
\end{equation}
an algebraic combination of the coefficients defined above. The condition $F>0$ is required for the onset of the parametric instability, as derived analytically in Section~\ref{sec:Derivation} and further discussed in Section~{\ref{section: Analytical Explanation}}.

In the zero-amplitude limit, $\hat{B}_{\perp}\to 0$, the coefficients $B$ and $C$ vanish, and $AB-CD\to0$. Therefore, the right-hand side of Equation~(\ref{Dispersion_short}) vanishes, and the dispersion relation reduces to
\begin{equation}
    VWX=0.
\end{equation}
In this limit, $V=0$, $W=0$, and $X=0$ reproduce waves propagating parallel to the magnetic field in a uniform plasma with temperature anisotropy. Specifically, $V=0$ corresponds to the sound-like branches, $W=0$ to the forward-propagating Alfv\'en-wave branch, and $X=0$ to the backward-propagating Alfv\'en-wave sideband branches.}

\begin{figure*}[ht!]
\centering
\includegraphics[width=\textwidth]{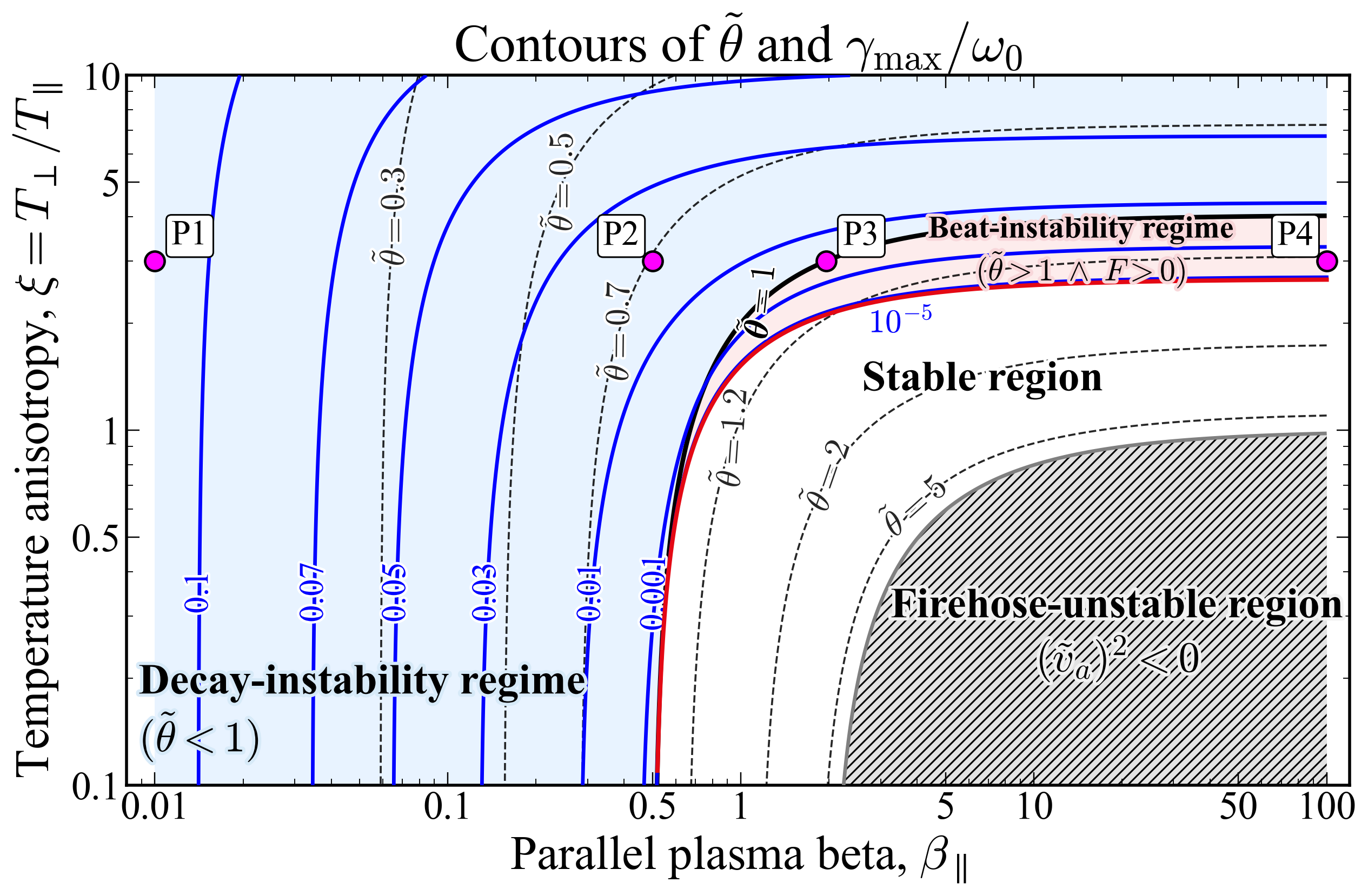}
\caption{\label{fig:Contours}
Contours of the numerically obtained maximum growth rate,
$\gamma_{\max}/\omega_0$ (blue), and $\tilde{\theta}$ (black)
in the $(\beta_{\parallel},\xi)$ parameter space for
$\hat{B}_{\perp}^{\,2}=0.01$.
\modhs{The blue contours correspond to
$\gamma_{\max}/\omega_0
=10^{-5}$, $0.001$, $0.01$, $0.03$, $0.05$, $0.07$, and $0.1$.}
The $\tilde{\theta}=1$ contour is shown as a solid black line,
while the other $\tilde{\theta}$ contours
($0.3$, $0.5$, $0.7$, $1.2$, $2$, and $5$)
are shown as dashed black lines.
\modhs{The light-blue and light-red shaded regions indicate the
decay-instability ($\tilde{\theta}<1$) and beat-instability
($\tilde{\theta}>1 \wedge F>0$) regimes, respectively, based on the analytical results in Section~\ref{sec:Derivation} and some numerical results in Section~\ref{theta classification}.
The gray solid curve indicates the firehose-instability threshold,
$\tilde{V}_a^{\,2}=0$, and the hatched region corresponds to the
firehose-unstable regime, $\tilde{V}_a^{\,2}<0$. The red solid curve represents the boundary $F=0$,
where the additional instability condition $F>0$
is analytically explained in Section~\ref{sec:Derivation}. The white region indicates that no instability occurs.}
The four magenta points (P1--P4) mark the parameter sets used for the
$\hat{\omega}$--$\hat{k}$ diagrams in
Figures~\ref{fig:Beat_Searching} and \ref{fig:Beat_Searching_100}: \modhs{
P1 and P2 are chosen to represent the PDI regime,
P3 the transition regime between PDI and the beat instability,
and P4 the beat-instability regime.}
}
\end{figure*}

The uncoupled sound-like \modhs{branches defined by $V=0$ are} given by
\begin{equation}
    \hat{\omega}^{2}
    =
    A\hat{k}^{2}
    \equiv
    \tilde{\theta}^{2}\hat{k}^{2}.
\end{equation}
After restoring the original (unnormalized) variables, it becomes
\begin{equation}
    \omega^2 = A \frac{\omega_{0}^2}{k_{0}^2} k^2 = \tilde{c}_{s}^2 k^2,
\end{equation}
        where 
\begin{equation}
 \tilde{\theta} \equiv \sqrt{A} = \sqrt{\tilde{\beta}(1+\frac{\hat{B}_{\perp}^{2} \xi}{3})} = \frac{\tilde{c}_{s}}{\tilde{v}_{a}},
\label{eq:tilde_theta}
\end{equation}
\begin{equation}
\tilde{v}_a
\equiv v_a
\sqrt{
1+\frac{\beta_{\parallel}(\xi-1)}{2\left(1+\hat{B}_{\perp}^2\right)}
},
\label{eq:vA_tilde}
\end{equation}
\begin{equation}
\tilde{c}_s
\equiv v_a
\sqrt{
\frac{\beta_{\parallel}\left(3+\hat{B}_{\perp}^2\xi\right)}
{2\left(1+\hat{B}_{\perp}^2\right)}
},
\label{eq:cs_tilde}
\end{equation}
\begin{equation}
    v_{a} \equiv \frac{B_{0}}{\sqrt{4 \pi \rho_0}}.
\end{equation}
$\tilde{v}_a$ and $\tilde{c}_s$ denote the Alfv\'en speed and the sound speed, respectively, modified by both the pump wave and temperature anisotropy. $v_a$ is the Alfvén speed \modhs{based on the background magnetic field $B_0$ in the ideal MHD.}
Note that $\tilde{v}_{a}/v_a(\equiv \tilde{V}_a) = 0$ means the threshold of firehose instability \modhs{in Figure \ref{fig:Contours}.}
The \modhs{uncoupled forward propagating Alfvén-wave branch defined by $W=0$}---written in terms of $\omega$ and $k$ normalized by the pump wave quantities---is given by
    \begin{equation}
        \hat{\omega}-\hat{k}=0,
    \end{equation}
    and after restoring the original (unnormalized) variables, it becomes
    \begin{equation}
        \omega = \tilde{v}_{a}k.
    \end{equation}
    Finally, \modhs{the uncoupled backward-propagating Alfv\'en-wave sideband branches defined by $X=0$}---written in terms of $\omega$ and $k$ normalized by the pump-wave quantities---are given by
    \begin{equation}
        (\hat{\omega}+\hat{k})^{2}-4=0,
    \end{equation}
    and after restoring the original (unnormalized) variables, it becomes
    \begin{equation}
        \omega\pm\omega_{0}=-\tilde{v}_{a}(k \pm k_{0}) 
    \end{equation}
    When $\tilde{\theta}$ exceeds/falls below unity, the sound-like branch becomes steeper/shallower than the forward-propagating Alfvén-wave branch in the $\omega$--$k$ plot, i.e., the sound-like phase speed becomes larger/smaller than the Alfvén-wave phase speed. 
\modhs{An important feature of parametric instability in the CGL model, which is absent in standard MHD, is that $\tilde{\theta}<1$ can occur even in the high-$\beta$ regime, such as $\beta_{\parallel}>1$ or $\beta>1$, and conversely $\tilde{\theta}>1$ can occur in the low-$\beta$ regime.
More fundamentally, this behavior arises because temperature anisotropy affects the Alfvén and sound speeds differently, owing to the different sensitivities of their respective restoring forces to temperature anisotropy (Appendix~\ref{app:restoring_force}).}

    As shown by \cite{JayantiHollweg1993}, in the ideal-MHD case the beat instability emerges for $ c_{\rm s}^2/v_{\rm a}^2>1$, namely in the regime where the sound-like phase speed $c_s$ exceeds the Alfv\'en-wave phase speed $v_a$. By analogy, the beat instability is also expected to occur in the CGL model in the $\tilde{\theta}>1$ regime, where the sound-like phase speed likewise overtakes the Alfv\'en-wave phase speed. We check this in the next Section \ref{theta classification}.

\begin{figure*}[ht!]
\centering
\includegraphics[width=\textwidth]{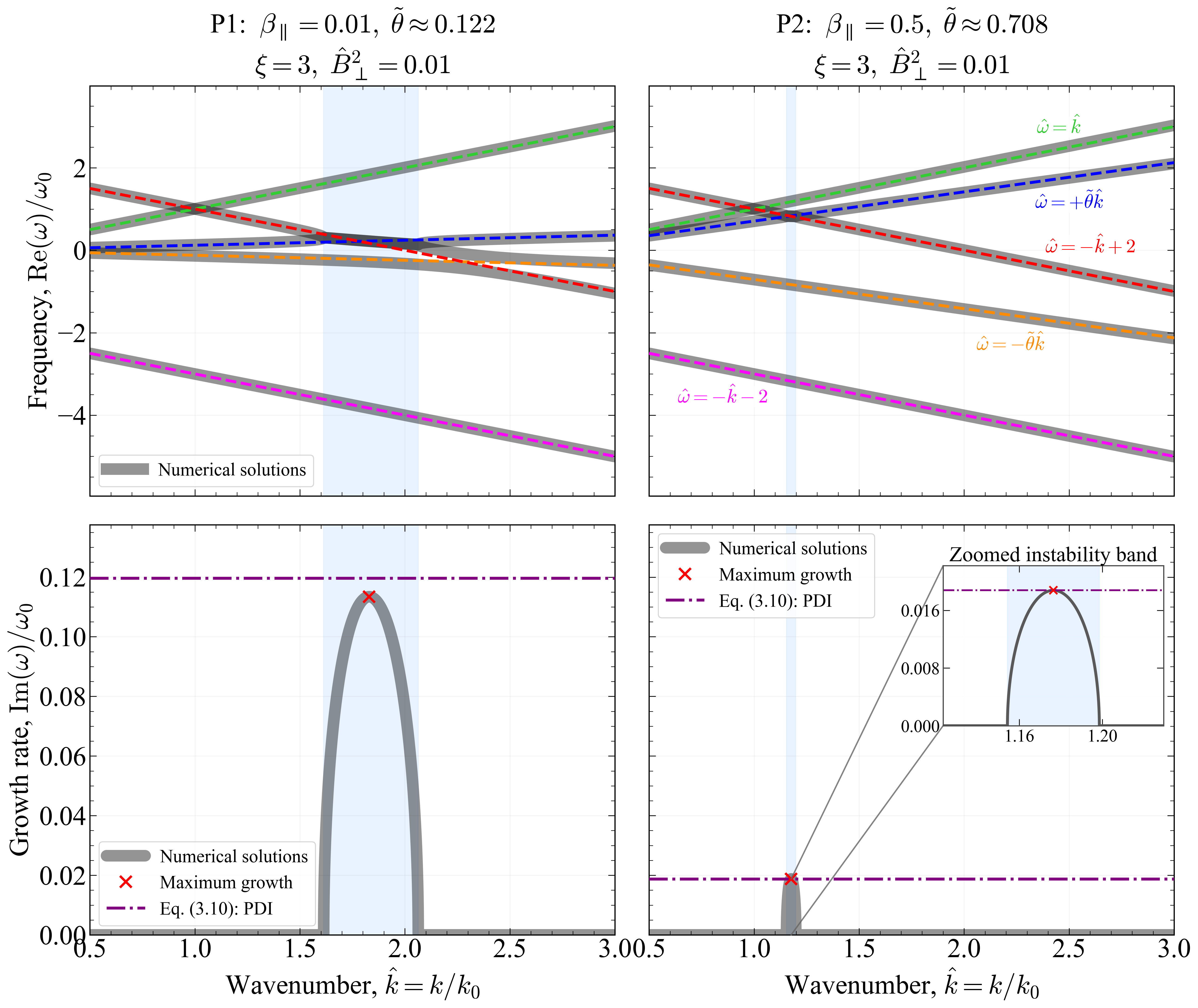}
\caption{\label{fig:Beat_Searching}
Real and imaginary parts of the numerical solutions of the dispersion
relation~(\ref{DispersionRelation}), \modhs{
$\widehat{\omega}=\omega/\omega_0$}, as functions of
$\hat{k}=k/k_0$ for the two low-$\tilde{\theta}$ cases P1 and P2
in Figure~\ref{fig:Contours}.
The left and right columns correspond to
$(\beta_{\parallel},\xi,\hat{B}_{\perp}^{\,2})=(0.01,3,0.01)$
($\tilde{\theta}\approx0.122$) and
$(0.5,3,0.01)$ ($\tilde{\theta}\approx0.708$), \modhs{respectively.
The upper panels show $\mathrm{Re}(\omega)/\omega_{0}$, while the lower
panels show $\mathrm{Im}(\omega)/\omega_{0}$.
The thick grey solid curves represent the numerical solutions of
Equation~(\ref{DispersionRelation}).
In the upper panels, the colored dashed lines indicate the corresponding branches:
the blue and orange dashed lines represent the forward- and
backward-propagating sound-like branches,
$\hat{\omega}=+\tilde{\theta}\hat{k}$ and
$\hat{\omega}=-\tilde{\theta}\hat{k}$, respectively;
the green dashed line represents the forward-propagating Alfv\'en branch,
$\hat{\omega}=\hat{k}$;
and the red and purple dashed lines represent the two
backward-propagating Alfv\'en sideband branches,
$\hat{\omega}=-\hat{k}+2$ and $\hat{\omega}=-\hat{k}-2$, respectively. The light-blue shaded regions indicate the wavenumber ranges where the decay instability occurs, corresponding to $\mathrm{Im}(\hat{\omega})>0$.
The red crosses in the lower panels indicate the location at which
$\mathrm{Im}(\hat{\omega})$ reaches its maximum.
In the lower panels, the purple dash-dotted line shows the analytical estimates of the maximum growth rate given by
Equation~(\ref{eq:Gmax}) for the PDI regime.}
}
\end{figure*}

\begin{figure*}[ht!]
\centering
\includegraphics[width=\textwidth]{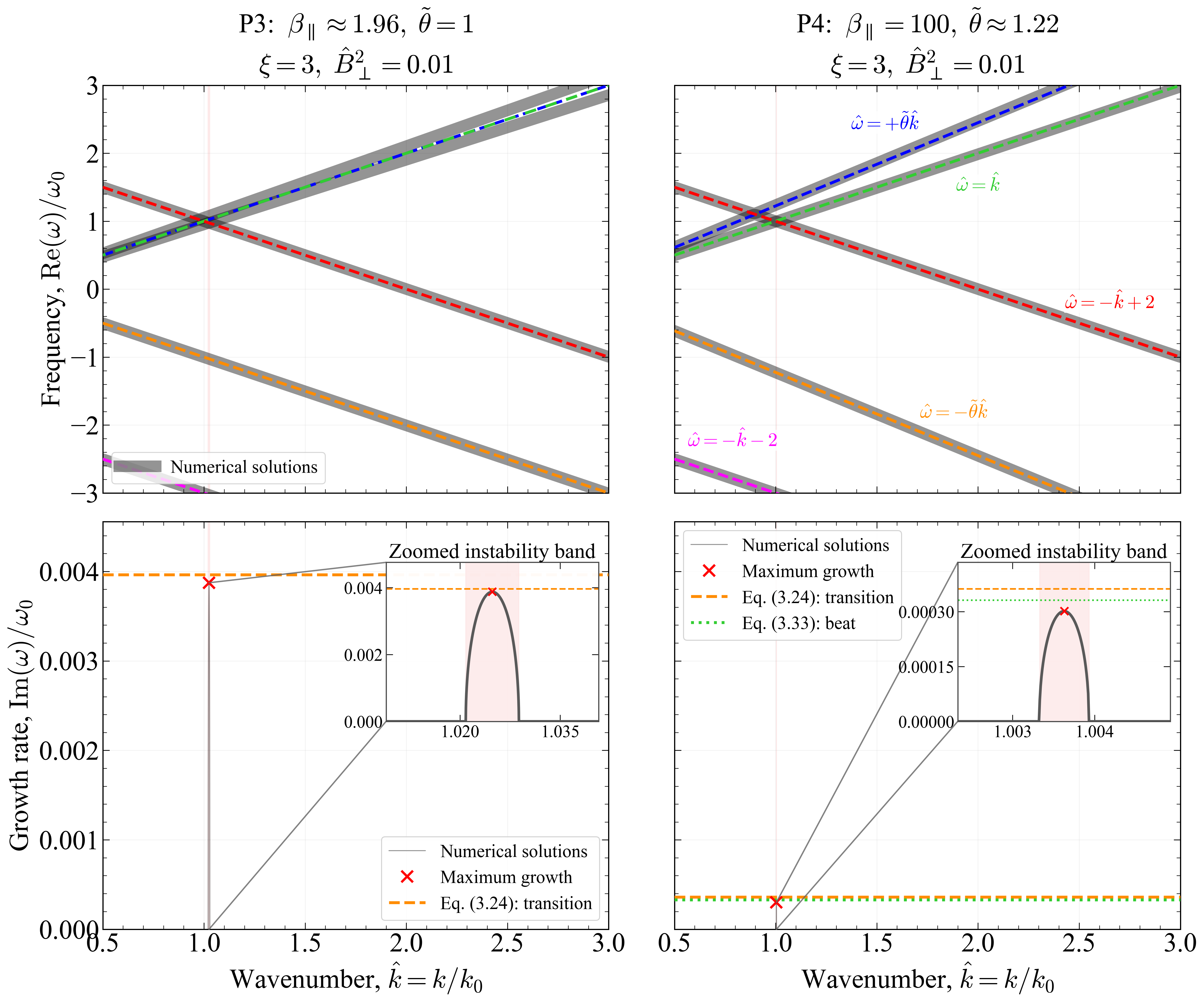}
\caption{\label{fig:Beat_Searching_100}
Same format as Figure~\ref{fig:Beat_Searching}, but for the two larger-$\tilde{\theta}$
cases, P3 and P4 in Figure~\ref{fig:Contours}:
$(\beta_{\parallel},\xi,\hat{B}_{\perp}^{\,2})
\approx(1.96,3,0.01)$ and $(100,3,0.01)$, corresponding to
$\tilde{\theta}=1$ and $\approx1.22$, respectively.
 In the high-$\beta_{\parallel}$ case (P4), the dominant coupling occurs between the forward- and backward-propagating Alfv\'en branches, corresponding to the beat instability. The light-red shaded regions indicate the unstable wavenumber ranges in the transition (P3) and beat-instability (P4) regimes, corresponding to $\mathrm{Im}(\hat{\omega})>0$. In the transition case (P3) between the PDI and beat-instability regime, where $\tilde{\theta}=1$, the sound-like and forward-propagating Alfv\'en branches coincide, but the numerical solutions of the full dispersion relation do not exactly follow this degenerate branch \modhs{because the finite-amplitude pump wave affects these branches. The orange dashed and green dotted horizontal lines in the lower-right panel
show the analytical estimates of the maximum growth rate given by
Equation~(\ref{Transition regime}) for the transition regime and Equation~(\ref{Gamma_Beat}) for the
beat-instability regime, respectively.}
}
\end{figure*}

\subsection{$\tilde{\theta}$-regime classification and $\hat{\omega}$-$\hat{\kvar}$ plot} \label{theta classification}


We investigate whether the beat instability exists and exhibits a finite growth rate in the CGL model by examining the corresponding $\omega$--$k$ plots, for different values of $\tilde{\theta}$. Figure~\ref{fig:Contours} provides an overview of how $\tilde{\theta}$ and the maximum growth rate vary in the $(\beta_{\parallel}, \xi)$ parameter space at fixed $\hat{B}_{\perp}^{2}=0.01$: the black contours show $\tilde{\theta}$, the blue contours show the maximum growth rate $\gamma_{\max}/\omega_0$ numerically obtained from the dispersion relation (\ref{DispersionRelation}), the light-blue and light-red shaded regions correspond to the decay-instability ($\tilde{\theta}<1$) and beat-instability ($\tilde{\theta}>1$ and $F>0$) regimes, the red solid curve marks $F=0$ as the threshold of the parametric instability (explained in Section~\ref{sec:Derivation}), the grey solid curve marks the threshold of firehose instability $\tilde{v}_{a}/v_a=0$, the gray hatched region corresponds to the firehose-unstable regime ($\tilde{v}_{a}^2<0$), and the magenta points (P1--P4) indicate the representative parameter sets examined in more detail. 
Figures~\ref{fig:Beat_Searching} and \ref{fig:Beat_Searching_100} then show the corresponding $\hat{\omega}$--$\hat{k}$ diagrams for these representative points, allowing us to identify which branches are involved in the wave-wave coupling.
The parameter set explored is $\xi = 3$, $\beta_{\parallel} = [0.01, \ 0.5, \ 1.01/0.515, \ 100]$, and $\hat{B}_{\perp}^{2} = 0.01$.
For $\xi = 3$ and $\hat{B}_{\perp}^{2} = 0.01$ in (\ref{eq:tilde_theta}), \modhs{$\beta_{\parallel} = 1.01/0.515$ corresponds to $\tilde{\theta}=1$, where the sound-like and Alfv\'enic phase speeds are equal and the forward-propagating sound-like and Alfv\'en-wave branches coincide in the $\hat{\omega}$--$\hat{k}$ diagram. The corresponding value,
\[
\beta_{\parallel}
=
\frac{1.01}{1.5\times1.01-1}
=
\frac{1.01}{0.515} 
\approx
1.96,
\]
is therefore chosen as the representative parameter for the transition regime between PDI and the beat instability.}



Figure~\ref{fig:Contours} shows, consistent with \citet{Tenerani2017}, that the maximum growth rate tends to increase toward lower $\beta_{\parallel}$ and larger $\xi$. Over the same parameter range, $\tilde{\theta}$ tends to decrease. Overall, smaller $\tilde{\theta}$ is associated with larger $\gamma_{\max}/\omega_0$. This trend is broadly consistent with the ideal-MHD result that the maximum growth rate increases as $c_s/v_a$ decreases. More importantly, Figure~\ref{fig:Contours} shows that temperature anisotropy affects not only the maximum growth rate but also the occurrence and type of parametric instability. At fixed high $\beta_{\parallel}$, increasing $\xi$ from the firehose-unstable region leads successively to the stable region where no parametric instability occurs, beat-instability, and decay-instability regimes. The existence of the stable region contrasts with the ideal-MHD case, in which finite-amplitude circularly polarized Alfvén waves are parametrically unstable over a wide range of the sound-to-Alfvén speed ratio, including both the low- and high-$\beta$ regimes \citep{JayantiHollweg1993}. In addition, the beat-instability regime becomes increasingly narrow toward smaller $\xi$ and disappears in the limit $\xi\to0^+$, as analytically explained in Section~\ref{section: Analytical Explanation}.

Figures~\ref{fig:Beat_Searching} and~\ref{fig:Beat_Searching_100} show the real and imaginary parts of the normalized frequency, $\hat{\omega}=\omega/\omega_0$, as functions of $\hat{k}=k/k_0$ in the upper and lower panels, respectively. The thick gray solid curves represent the numerical solutions of the dispersion relation (\ref{DispersionRelation}), while the colored dashed lines in the upper panels indicate the corresponding sound-like and Alfv\'en-wave branches. The light-blue and light-red shaded regions indicate the unstable wavenumber ranges, where $\mathrm{Im}(\hat{\omega})>0$, for the decay-instability (P1 and P2) and transition/beat-instability (P3 and P4) cases, respectively. The red crosses in the lower panels indicate the locations of the maximum growth rates. \modhs{For comparison, the lower panels of Figures~\ref{fig:Beat_Searching} and~\ref{fig:Beat_Searching_100} also show the analytical maximum growth rates derived in Section~\ref{sec:Derivation}. The purple dash-dotted, orange dashed, and green dotted horizontal lines correspond to the PDI, transition-regime, and beat-instability maximum growth rates given by Equations~(\ref{eq:Gmax}), (\ref{Transition regime}), and~(\ref{Gamma_Beat}), respectively. These lines indicate the predicted maximum growth rate for each parameter set and can be compared directly with the numerical maximum growth rates.}

For P1 and P2 in Figure~\ref{fig:Beat_Searching}, we find that PDI occurs, with the dominant coupling between the forward-propagating sound-like branch and the backward-propagating Alfv\'en-wave branch. The PDI analytical maximum growth rate reproduces the numerical maximum growth rates for these cases. At P3 in Figure~\ref{fig:Beat_Searching_100}, where $\tilde{\theta}=1$, the analytical maximum growth rate for the transition regime closely reproduces the numerical maximum growth rate. By contrast, at P4, where $\beta_{\parallel}=100$ and $\tilde{\theta}\approx1.22$, the dominant coupling is between the forward- and backward-propagating Alfv\'en-wave branches, indicating that the beat instability also arises in the CGL model. The analytical maximum growth rate for the beat instability provides a closer estimate than the transition-regime one. These comparisons illustrate, for these representative parameter sets, how the analytical expression that best describes the numerical maximum growth rate changes systematically with $\tilde{\theta}$: from the PDI approximation for $0<\tilde{\theta}<1$, to the transition approximation near $\tilde{\theta}=1$, and finally to the beat-instability approximation for $\tilde{\theta}>1$. A more systematic assessment of the accuracy and range of validity of these analytical expressions over a broader parameter space is presented in Section~\ref{sec:Comparison}.

However, the beat instability does not necessarily occur for $\tilde{\theta}>1$, as indicated by the stable region in Figure~\ref{fig:Contours}. In addition to $\tilde{\theta}>1$, the occurrence of the beat instability requires the condition $F(\beta_{\parallel},\xi,\hat{B}_{\perp})>0$. We analytically derive this additional instability condition in Section~\ref{sec:Derivation} and discuss its implications for the instability regimes in Section~\ref{section: Analytical Explanation}.

\section{Derivation} \label{sec:Derivation}

In this section, we derive the maximum growth rate from equation~(\ref{DispersionRelation}) in each \(\tilde{\theta}\) regime in the small-amplitude limit of the pump wave, $\hat{B}_{\perp}^2 \ll 1$, by following the same procedure as in \citet{JayantiHollweg1993}.

\subsection{PDI: $0<\tilde{\theta}<1$}\label{sec:PDI_Growth_Rate}

We first consider the regime $0<\tilde{\theta}<1$. This regime is not valid when $\tilde{\theta}$ is too close to either 0 or 1. 
We take the frequency $\hat{\omega}$ and the wavenumber $\hat{k}$ as follows:
\begin{equation}
    \hat{\omega}=\hat{\omega}_{1} + \delta{\hat{\omega}}, \quad \hat{k}=\hat{k}_{1} + \delta{\hat{k}}
\end{equation}
Assuming the ordering
\begin{equation}
\hat{B}_{\perp} \sim \delta\hat{\omega} \sim \delta\hat{k} \sim \mathcal{O}(\hat{B}_{\perp})\ll 1,
\end{equation}
we expand the dispersion relation (\ref{DispersionRelation}) about the resonance point $(\hat{\omega}_1,\hat{k}_1)$, where the forward sound-like branch, $\hat{\omega}=\tilde{\theta}\hat{k}$, intersects the backward-propagating sideband Alfv\'en branch, $\hat{\omega}+\hat{k}-2=0$. This point is given by
\begin{equation}
    \hat{\omega}_{1}=\frac{2\tilde{\theta}}{1+\tilde{\theta}},\quad
    \hat{k}_{1}=\frac{2}{1+\tilde{\theta}}.
    \label{PDI_resonance_point}
\end{equation}
Keeping only the leading-order contribution on the left hand side of the dispersion relation (\ref{DispersionRelation}), we obtain
\begin{equation}
\begin{aligned}
    (LHS)
    &\sim 8(\hat{\omega}_{1}-\hat{k}_{1})(\hat{\omega}_{1}\delta\hat{\omega}-A\hat{k}_{1}\delta\hat{k})(\delta\hat{\omega}+\delta\hat{k}) \\
    &\sim \mathcal{O}(\hat{B}_{\perp}^2).
\end{aligned}
\end{equation}
The right-hand side to the same order is
\begin{equation}
\begin{aligned}
    (RHS) &= (C-\tilde{\theta}^2 B+AB-CD)\frac{8(1-\tilde{\theta})^2}{(1+\tilde{\theta})^4} \\
    &\equiv \hat{B}_{\perp}^2 \frac{8(1-\tilde{\theta})^2}{(1+\tilde{\theta})^4}E.
\end{aligned}
\end{equation}
Matching the lowest-order terms on both sides yields
\begin{equation}
\delta\hat{\omega}^{2}
+(1-\tilde{\theta})\,\delta\hat{k}\,\delta\hat{\omega}
-\tilde{\theta}\,\delta\hat{k}^{2}
+\,\hat{B}_{\perp}^{2} \frac{1-\tilde{\theta}}{4\tilde{\theta}(1+\tilde{\theta})^{2}}\,E=0.
\label{eq:quadratic}
\end{equation}
The coefficient $E$ is defined by
\begin{equation}
\begin{aligned}
E &\equiv
\left[
\frac{C}{\hat{B}_{\perp}^2}
-\tilde{\theta}^2 \frac{B}{\hat{B}_{\perp}^2}
+\frac{AB-CD}{\hat{B}_{\perp}^2}
\right]
\\[4pt]
&=\frac{1}{\hat{B}_{\perp}^2}(1-D)C .
\end{aligned}
\end{equation}
The growth rate is given by the imaginary part of $\delta\hat{\omega}$:
\begin{equation}
\hat{\gamma}(\delta\hat{k})=\frac{1}{2}\sqrt{\,\hat{B}_{\perp}^{2}\frac{1-\tilde{\theta}}{\tilde{\theta}(1+\tilde{\theta})^{2}}\,E-(1+\tilde{\theta})^{2}\delta\hat{k}^{2}\,}.
\end{equation}
An unstable solution exists only when
\begin{equation}
    -\hat{B}_{\perp}\tilde{\theta}^{-1/2}\frac{\sqrt{1-\tilde{\theta}}}{(1+\tilde{\theta})^2}E^{1/2}
    < \delta\hat{k} <
    \hat{B}_{\perp}\tilde{\theta}^{-1/2}\frac{\sqrt{1-\tilde{\theta}}}{(1+\tilde{\theta})^2}E^{1/2}.
\end{equation}
The maximum growth rate is attained at $\delta\hat{k}=0$, giving
\begin{equation}
\begin{aligned}
\hat{\gamma}_{\max}
&\approx \frac{1}{2}\hat{B}_{\perp}
\tilde{\theta}^{-1/2}\frac{\sqrt{1-\tilde{\theta}}}{1+\tilde{\theta}}E^{1/2}.
\label{eq:Gmax}
\end{aligned}
\end{equation}

Equation (\ref{eq:Gmax}) indicates that a positive maximum growth
rate requires $\hat{B}_{\perp}>0$,
$0<\tilde{\theta}<1$, and $E(\beta_{\parallel},\xi, \hat{B}_{\perp})>0$.
Interestingly, the condition $E>0$ is automatically
satisfied in $0<\tilde{\theta}<1$.
To show this, we first note that
\begin{equation}
\tilde{\beta}
=
\left(\frac{v_a}{\tilde{v}_a}\right)^2
\frac{3\beta_{\parallel}}
{2(1+\hat{B}_{\perp}^2)}
>0
\end{equation}
for a firehose-stable plasma.
Since $\xi>0$, we obtain
\begin{equation}
A-D
=
\frac{\tilde{\beta}\xi}{3}
(1+\hat{B}_{\perp}^2)>0.
\end{equation}
Thus, in the PDI regime,
$D<A=\tilde{\theta}^2<1$,
which implies $1-D>0$.
Furthermore, rewriting $C$ as
\begin{equation}
C=
\frac{\hat{B}_{\perp}^2}
{1+\hat{B}_{\perp}^2}
\left[
(1-D)
+\frac{3+\tilde{\beta}}{3}
\hat{B}_{\perp}^2
\right],
\end{equation}
we find $C>0$ for $\hat{B}_{\perp}>0$, $D<1$, and $\tilde{\beta}>0$.
Therefore, $E=(1-D)C/\hat{B}_{\perp}^2>0$,
and the condition $E>0$ imposes no additional
constraint on the occurrence of PDI within $0<\tilde{\theta}<1$.

\subsection{Transition regime: $\tilde{\theta} \approx 1$}\label{Transition_regime}

We next turn to the regime $\tilde{\theta}\approx 1$, where the forward sound-like branch approaches the forward Alfv\'en branch. In this case, we expand the dispersion relation (\ref{DispersionRelation}) about the resonance point $(\hat{\omega},\hat{k})=(1,1)$, which satisfies both $\hat{\omega}=\hat{k}$ for the forward Alfv\'en wave and $\hat{\omega}+\hat{k}-2=0$ for the backward-propagating Alfv\'en wave. 
We take the frequency $\hat{\omega}$ and the wavenumber $\hat{k}$ as follows:
\begin{equation}
\hat{\omega}=1+\delta\hat{\omega},\qquad
\hat{k}=1+\delta \hat{k}.
\label{eq:first_expand}
\end{equation}
The ordering is taken to be
\begin{equation}
\begin{aligned}
    &\hat{B}_{\perp}\sim |\tilde{\theta}-1| \sim \delta\hat{\omega} \sim \delta\hat{k} \sim \mathcal{O}(\hat{B}_{\perp}) \ll 1, \\
    &C \sim B \sim AB-CD \sim \mathcal{O}(\hat{B}_{\perp}^2) \ll 1.
\end{aligned}
\end{equation}
With this ordering, the left-hand side of the dispersion relation becomes
\begin{equation}
\begin{aligned}
(LHS)
&=VWX \\
&=2(\delta\hat{\omega}+\delta\hat{k})\left\{4(\delta\hat{\omega}-\delta\hat{k})^2+4(1-\tilde{\theta})(\delta\hat{\omega}-\delta\hat{k})\right\} \\
&\quad +6(\delta\hat{\omega}^2-\delta\hat{k}^2)^2 \\
&\quad -2(\tilde{\theta}-1)(\delta\hat{\omega}-\delta\hat{k})(\delta\hat{\omega}+\delta\hat{k})(\delta\hat{\omega}+9\delta\hat{k}) \\
&\quad -4(\tilde{\theta}-1)^{2} (\delta{\hat{\omega}}^{2} - \delta{\hat{k}}^{2}) +\mathcal{O}(\hat{B}_{\perp}^5) \\
&\sim \mathcal{O}(\hat{B}_{\perp}^3)+\mathcal{O}(\hat{B}_{\perp}^4)+\mathcal{O}(\hat{B}_{\perp}^5).
\end{aligned}
\label{Beat_theta1_LHS}
\end{equation}
The right-hand side becomes:
\begin{equation}
\begin{aligned}
(RHS)
&= C\hat{k}^2 Z - B\hat{\omega}^2 Y + (AB-CD)\hat{k}^2 Y \\
&= 2\left(C-B+AB-CD\right)(\delta\hat{\omega}+\delta\hat{k}) \\
&\quad +(4C-4B)\delta\hat{\omega}^2 + \left[6C-6B+6(AB-CD)\right]\delta\hat{\omega}\delta\hat{k} \\
&\quad +\left[4C-4B+8(AB-CD)\right]\delta\hat{k}^2 + \mathcal{O}(\hat{B}_{\perp}^5) \\
&\sim \mathcal{O}(\hat{B}_{\perp}^3)+\mathcal{O}(\hat{B}_{\perp}^4)+\mathcal{O}(\hat{B}_{\perp}^5).
\end{aligned}
\label{Beat_Theta1_RHS}
\end{equation}
Retaining the leading-order terms and setting the two sides equal, we obtain
\begin{equation}
2(\delta\hat{\omega}+\delta\hat{k})
\left\{
4(\delta\hat{\omega}-\delta\hat{k})^2
+4(1-\tilde{\theta})(\delta\hat{\omega}-\delta\hat{k})
-F
\right\}
=0,
\label{Beat1_ThreeStraight}
\end{equation}
where
\begin{equation}
    F \equiv C-B+AB-CD.
\end{equation}
Equation~(\ref{Beat1_ThreeStraight}) describes three straight lines in the $(\delta\hat{\omega},\delta\hat{k})$ plane. One of them, $\delta\hat{\omega}=-\delta\hat{k}$, corresponds to the backward-propagating Alfv\'en branch passing through $(1,1)$. The remaining two lines are nearly parallel to the forward Alfv\'en branch, with one lying above and the other below the point $(1,1)$. Their intersections with $\delta\hat{\omega}=-\delta\hat{k}$ are
\begin{equation}
\begin{aligned}
\delta\hat{\omega}_{\pm} &= -\delta\hat{k}_{\pm}, \\
\delta\hat{k}_{\pm} &= \frac{1-\tilde{\theta}\pm\left[(1-\tilde{\theta})^2+F\right]^{1/2}}{4}.
\end{aligned}
\label{Beat1_intersection}
\end{equation}
The instability occurs near the intersection corresponding to the plus sign in equation~(\ref{Beat1_intersection}). We expand the equation equating (\ref{Beat_theta1_LHS}) and (\ref{Beat_Theta1_RHS}) around that point:
\begin{equation}
\begin{aligned}
\delta\hat{\omega} &= \delta\hat{\omega}_{+}+\delta\hat{\omega}_{2}, \\
\delta\hat{k} &= \delta\hat{k}_{+}+\delta\hat{k}_{2}.
\end{aligned}
\end{equation}
This expansion leads to the approximate dispersion relation, where $\delta\hat{\omega}_2$ and $\delta\hat{k}_2$ are of order $\mathcal{O}(\hat{B}_{\perp}^{3/2})$:
\begin{equation}
8S(\delta\hat{\omega}_{2}^{2}-\delta\hat{k}_{2}^{2})
+\frac{F}{8}[S-(\tilde{\theta}-1)]^{2}
+\mathcal{O}(\hat{B}_{\perp}^{9/2})=0,
\end{equation}
with
\begin{equation}
    S \equiv \left[F+(\tilde{\theta}-1)^2\right]^{1/2}.
\end{equation}
The corresponding maximum growth rate is
\begin{equation} \label{Transition regime}
    \hat{\gamma}_{\max}\approx \frac{F^{1/2}[S-(\tilde{\theta}-1)]}{8S^{1/2}}.
\end{equation}

Equation (\ref{Transition regime}) indicates that a positive
maximum growth rate in the transition regime requires
$\hat{B}_{\perp}>0$ and
$F(\beta_{\parallel},\xi,\hat{B}_{\perp})>0$.
For $F>0$, we have
$S>|\tilde{\theta}-1|$, which ensures that
$S-(\tilde{\theta}-1)>0$.

Similar to the condition $E>0$ in the PDI regime,
the condition $F>0$ is automatically satisfied for
$\tilde{\theta}\leq1$ in a firehose-stable plasma.
This can be seen by rewriting $F$ as
\begin{equation*}
F=\hat{B}_{\perp}^2
\left[
(1-\tilde{\beta})
\left(1+\frac{\tilde{\beta}(1+\xi)}{3}\right)
+\left(\frac{\tilde{\beta}\xi}{3}\right)^2
\right].
\end{equation*}
Since $0<\tilde{\beta}\leq\tilde{\theta}^2\leq1$,
we obtain $F>0$ for $\hat{B}_{\perp}>0$ and $\xi>0$.
In contrast, for $\tilde{\theta}>1$, the condition
$F>0$ is not necessarily satisfied and thus provides
an additional instability condition within $\tilde{\theta}>1$.
The same condition also arises for the beat instability,
as shown in the following subsection.

\subsection{Beat Instability: $1<\tilde{\theta}$} \label{Beat_regime}
We expand (\ref{DispersionRelation}) around the resonance point $(\hat{\omega},\hat{k})=(1,1)$ which satisfies both the dispersion relation $\hat{\omega}=\hat{k}$ for the forward Alfvén wave and $\hat{\omega}+\hat{k}-2=0$ for the backward propagating sideband Alfvén wave when $\tilde{\theta}>1$, taking
\begin{equation}
\hat{\omega}=1+\delta\hat{\omega},\qquad
\hat{k}=1+\delta \hat{k}.
\end{equation}
The ordering assumptions are as follows:
\begin{equation}
\begin{aligned}
    &\hat{B}_{\perp}^2 \sim \delta{\hat{\omega}} \sim  \delta{\hat{k}} \sim C \sim B \sim AB-CD \sim \mathcal{O}(\hat{B}_{\perp}^2) \ll 1.
    \end{aligned}
\end{equation}
Expanding the left-hand side of equation (\ref{DispersionRelation}), we obtain 
\begin{equation}
    \begin{aligned}
        (LHS)
        &= VWX \\
        &= 4(1-A)(\delta\hat{\omega}-\delta\hat{k})(\delta\hat{\omega}+\delta\hat{k}) \\
        &\quad +(\delta\hat{\omega}-\delta\hat{k})(\delta\hat{\omega}+\delta\hat{k})
        \left[(9-A)\delta\hat{\omega}+(1-9A)\delta\hat{k}\right] \\
        &\quad +\mathcal{O}(\hat{B}_{\perp}^{8}).
    \end{aligned}
\label{Beat2_LHS}
\end{equation}
Similarly,
\begin{equation}
    \begin{aligned}
        (RHS)
        &= C\hat{k}^{2} Z - B\hat{\omega}^{2} Y + (AB-CD)\hat{k}^{2} Y \\
        &= 2\left[C-B+AB-CD\right](\delta\hat{\omega}+\delta\hat{k}) \\
        &\quad +(4C-4B)\delta\hat{\omega}^{2} \\
        &\quad +\left[6C-6B+6(AB-CD)\right]\delta\hat{\omega}\delta\hat{k} \\
        &\quad +\left[4C-4B+8(AB-CD)\right]\delta\hat{k}^{2}
        +\mathcal{O}(\hat{B}_{\perp}^{8}).
    \end{aligned}
\label{Beat2_RHS}
\end{equation}
Equating (\ref{Beat2_LHS}) and (\ref{Beat2_RHS}) in the lowest order $\mathcal{O}(\hat{B}_{\perp}^4)$, we obtain
\begin{equation}
    4(1-A)(\delta{\hat{\omega}}-\delta{\hat{k}})(\delta{\hat{\omega}}+\delta{\hat{k}})=2F(\delta{\hat{\omega}}+\delta{\hat{k}}).
\label{Beat2_straigtlines}
\end{equation}
(\ref{Beat2_straigtlines}) represents two straight lines. The one, $\delta{\hat{\omega}}=-\delta{\hat{k}}$, represents the root of the backward propagating Alfvén wave passing through the point (1,1). The other represents the forward propagating Alfvén wave modified by the pump wave. They intersect at the points
\begin{equation}
    \begin{aligned}
        &\delta{\hat{\omega}}_s = \frac{F}{4(1-A)}, \\
        &\delta{\hat{k}_s} = - \frac{F}{4(1-A)}.
    \end{aligned}
\end{equation}
Instability occurs near this point. We expand the equation equating (\ref{Beat2_LHS}) and (\ref{Beat2_RHS}) around that point:
\begin{equation}
    \begin{aligned}
        &\delta{\hat{\omega}}=\delta{\hat{\omega}_s} + \delta{\hat{\omega}}_2, \\
        &\delta{\hat{k}}=\delta{\hat{k}_s} + \delta{\hat{k}}_2 .
    \end{aligned}
\end{equation}
Then we get the approximate dispersion relation
\begin{equation}
    4(1-A)(\delta{\hat{\omega}}_{2}^2 - \delta{\hat{k}}_{2}^2) - \frac{F^3}{8(A-1)^2} = 0.
\end{equation}
Finally, noting that $A=\tilde{\theta}^{2}>1$
in the beat-instability regime, the corresponding maximum
growth rate is
\begin{equation}\label{Gamma_Beat}
    \hat{\gamma}_{\max} \approx \frac{F^{3/2}}{4\sqrt{2} (A-1)^{3/2}}.
\end{equation}

Equation (\ref{Gamma_Beat}) indicates that a positive maximum growth rate requires $\hat{B}_{\perp}>0$,
$\tilde{\theta}>1$, and $F>0$.
Unlike the condition $E>0$ in the PDI regime,
the condition $F>0$ imposes an additional constraint
on the occurrence of the beat instability.
This condition plays a key role in determining the
onset of the beat instability in the high-$\beta_{\parallel}$
limit, as discussed in Section~\ref{section: Analytical Explanation}.

\subsection{Small-$\tilde{\theta}$ regime: $\tilde{\theta}\approx0$}

The analytical expression derived in Section~\ref{sec:PDI_Growth_Rate}
is no longer valid as $\tilde{\theta}$ approaches
zero.
In this limit, the resonance point
$(\hat{\omega}_1,\hat{k}_1)$ given by
Equation (\ref{PDI_resonance_point}) approaches $(0,2)$.
To derive the maximum growth rate in this regime,
we expand Equation (\ref{DispersionRelation}) around this point, taking
\begin{equation}
\begin{aligned}
\hat{\omega}&=\delta\hat{\omega},\\
\hat{k}&=2+\delta\hat{k}.
\end{aligned}
\end{equation}
Here, we consider the small-$\tilde{\theta}$ regime
at finite temperature anisotropy ($\xi=\mathcal{O}(1)$).
The ordering assumptions are as follows:
\begin{equation}
\begin{aligned}
\hat{B}_{\perp}^2
&\sim A(=\tilde{\theta}^2)
\sim C\sim D
\sim \mathcal{O}(\hat{B}_{\perp}^2),\\
B&\sim \mathcal{O}(\hat{B}_{\perp}^4),\\
\delta\hat{\omega}
&\sim\delta\hat{k}
\sim \mathcal{O}(\hat{B}_{\perp}^{2/3}).
\end{aligned}
\end{equation}
Expanding the left-hand side of Equation (\ref{DispersionRelation}), we obtain
\begin{equation}
    LHS \sim \delta{\hat{\omega}}^2 \cdot (-2) \cdot
    4(\delta{\hat{\omega}} + \delta{\hat{k}})
    + \mathcal{O}(\hat{B}_{\perp}^{8/3})
\label{PDI2_LHS}
\end{equation}
Similarly,
\begin{equation}
\begin{aligned}
    RHS \sim 8C + \mathcal{O}(\hat{B}_{\perp}^{8/3})
\end{aligned}
\label{PDI2_RHS}
\end{equation}
Equating (\ref{PDI2_LHS}) and (\ref{PDI2_RHS}) in the lowest order, we obtain
\begin{equation}
    -8\delta{\hat{\omega}}^2
    (\delta{\hat{\omega}}+\delta{\hat{k}}) = 8C
\label{PDI2_lowest}
\end{equation}
Equation (\ref{PDI2_lowest}) gives the maximum growth rate
$\hat{\gamma}_{\max}$ when $\delta{\hat{k}}=0$:
\begin{equation}
    \hat{\gamma}_{\max}
    \approx \frac{\sqrt{3}}{2} C^{1/3}
    \label{small_theta_PDI}
\end{equation}
In the low-$\beta_{\parallel}$ limit with finite
$\xi=\mathcal{O}(1)$, the coefficient
$C$ reduces to $\hat{B}_{\perp}^2$.
Therefore, Equation (\ref{small_theta_PDI}) reduces to
$\hat{\gamma}_{\max}\approx
(\sqrt{3}/2)\hat{B}_{\perp}^{2/3}$,
recovering the cold-MHD result,
with the dependence on temperature anisotropy
vanishing at leading order.

As shown in Section~\ref{sec:PDI_Growth_Rate},
$C>0$ is automatically satisfied for
$\hat{B}_{\perp}>0$ and $\tilde{\theta}<1$
in a firehose-stable plasma.
Thus, no additional instability condition arises in
the small-$\tilde{\theta}$ regime within the
present approximation.

A rough estimate of the crossover between the
small-$\tilde{\theta}$ approximation and PDI approximation derived in Section~\ref{sec:PDI_Growth_Rate}
can be obtained by equating
Equations~(\ref{small_theta_PDI}) and
(\ref{eq:Gmax}).
Denoting the corresponding value of
$\tilde{\theta}$ by $\tilde{\theta}_{*}$,
we obtain
\begin{equation}
\frac{
3\tilde{\theta}_{*}(1+\tilde{\theta}_{*})^2
}{
1-\tilde{\theta}_{*}
}
=
(1-D)C^{1/3}.
\label{eq:small_theta_crossover}
\end{equation}
In the small-$\tilde{\theta}$ limit with
$\xi=\mathcal{O}(1)$,
$C\simeq\hat{B}_{\perp}^{2}$ and $D\simeq0$,
yielding
\begin{equation}
\tilde{\theta}_{*}
\simeq\frac{1}{3}\hat{B}_{\perp}^{2/3}.
\label{eq:small_theta_crossover_approx}
\end{equation}
This value provides an approximate criterion for selecting between the two analytical expressions.

\begin{figure*}[t]
\centering

\includegraphics[width=0.9\textwidth]{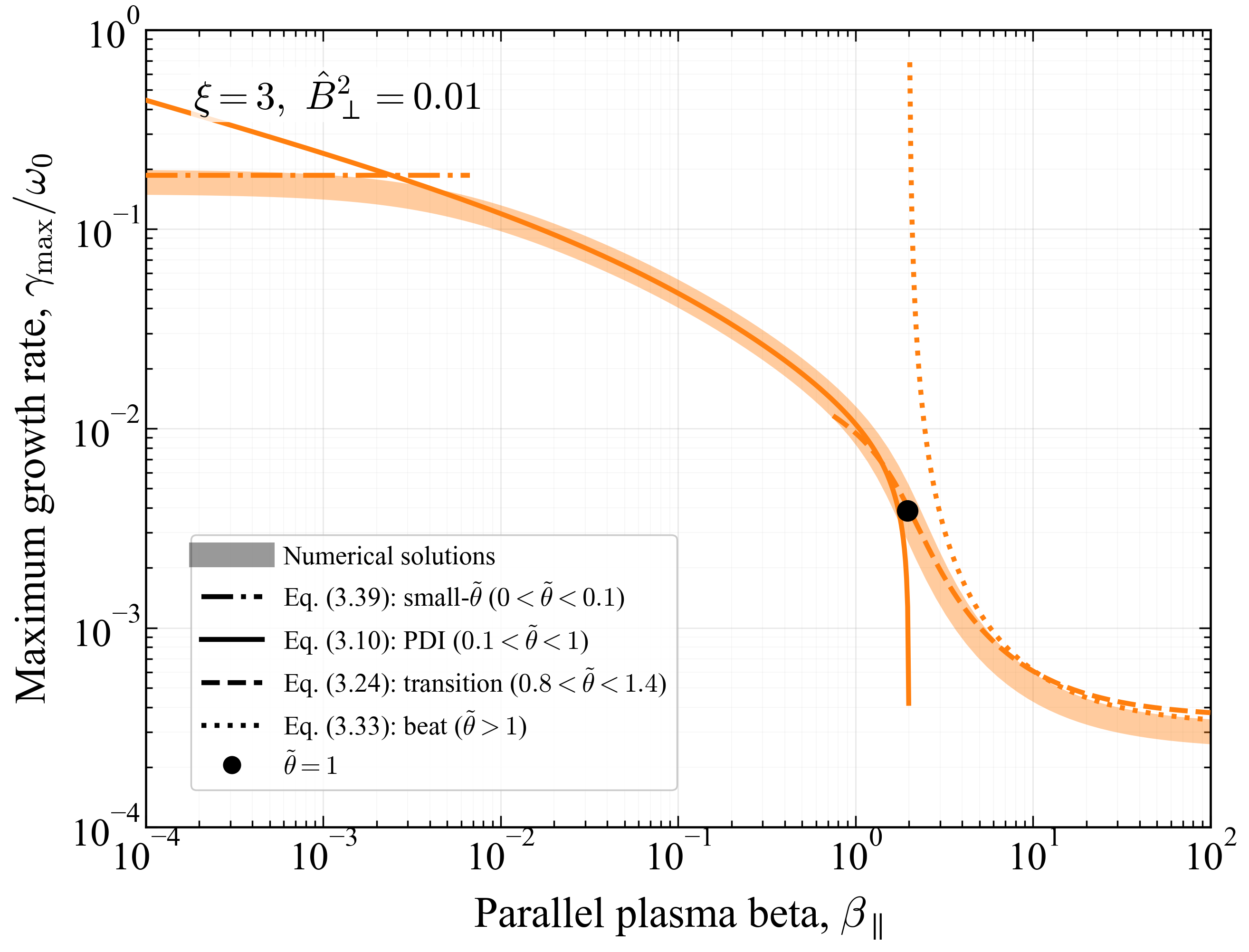}




\caption{
Comparison between the numerical and analytical maximum growth rates
as functions of $\beta_{\parallel}$ for
$\xi=3$ and $\hat{B}_{\perp}^{2}=0.01$.
The thick orange solid curve represents the numerical maximum growth rate
obtained from the full dispersion relation
(\ref{DispersionRelation}), while the other curves represent the analytical approximations derived in
Section~\ref{sec:Derivation}.
The orange dash-dotted curve, solid line, dashed curve, and dotted curve
correspond to the small-$\tilde{\theta}$ approximation
in Equation~(\ref{small_theta_PDI}),
the PDI approximation in Equation~(\ref{eq:Gmax}),
the transition-regime approximation in
Equation~(\ref{Transition regime}),
and the beat-instability approximation in
Equation~(\ref{Gamma_Beat}), respectively.
The black point indicates $\tilde{\theta}=1$,
corresponding to the transition between the PDI and
beat-instability regimes.
}
\label{Fig4}

\end{figure*}

\begin{sidewaysfigure*}[t]
    \centering

    \includegraphics[
        width=0.92\textheight,
        height=0.85\textwidth,
        keepaspectratio
    ]{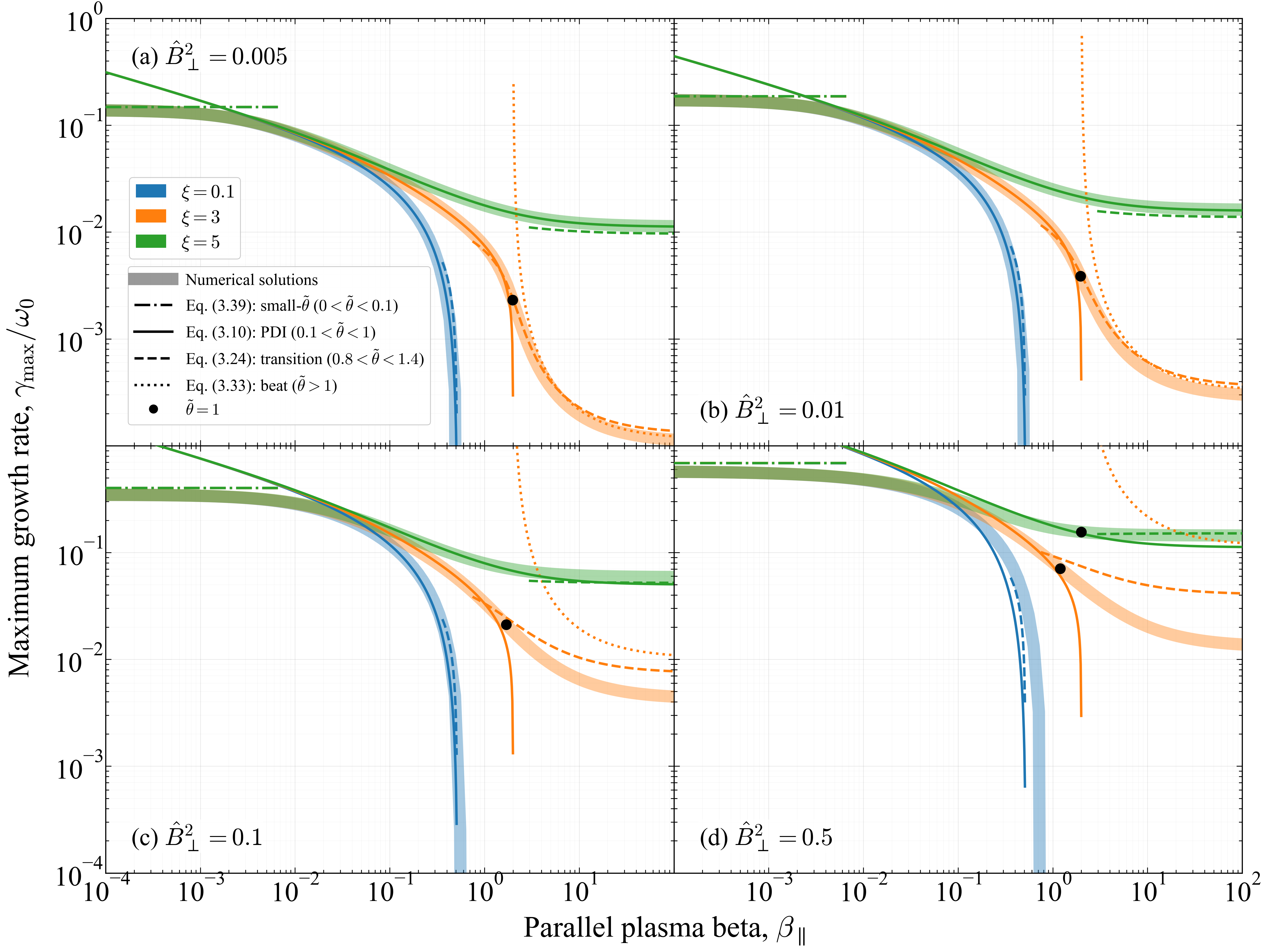}

\caption{
Comparison between the numerical and analytical maximum growth rates
as functions of $\beta_{\parallel}$ for
(a) $\hat{B}_{\perp}^{2}=0.005$,
(b) $\hat{B}_{\perp}^{2}=0.01$,
(c) $\hat{B}_{\perp}^{2}=0.1$, and
(d) $\hat{B}_{\perp}^{2}=0.5$.
The line styles follow the same conventions
as in Figure~\ref{Fig4}, except that the colors indicate the temperature anisotropy $\xi$:
blue for $\xi=0.1$, orange for $\xi=3$,
and green for $\xi=5$.
}
\label{Fig5}

\end{sidewaysfigure*}

\begin{figure*}[!t]
\centering

\includegraphics[width=0.9\textwidth]{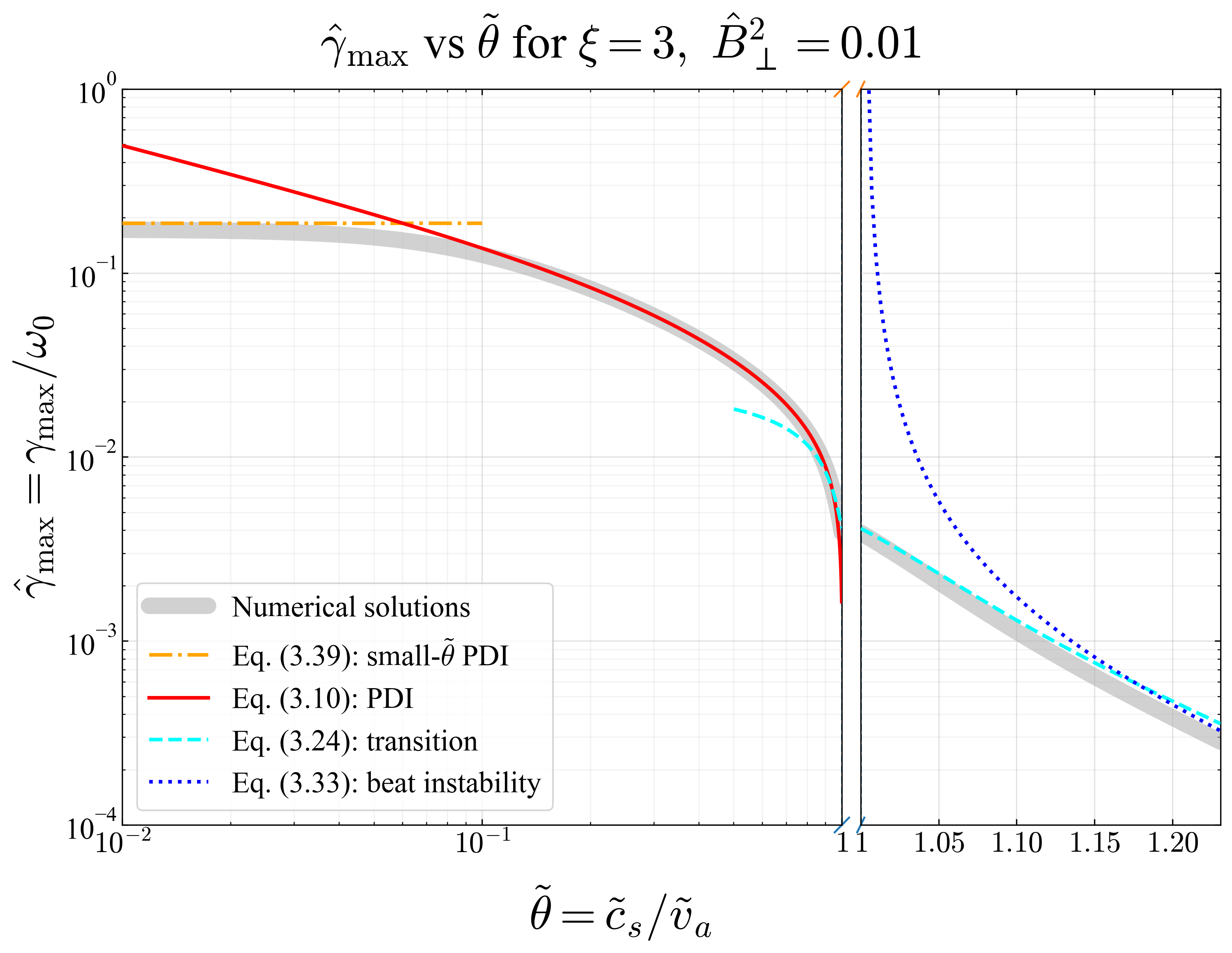}




\caption{
\modhs{Comparison between the numerical and analytical maximum growth rates as functions of $\tilde{\theta}=\tilde{c}_s/\tilde{v}_a$ for $\xi=3$ and $\hat{B}_{\perp}^{2}=0.01$. This comparison illustrates how the applicability of the four analytical expressions is organized by $\tilde{\theta}$. The thick gray solid curve represents the numerical maximum growth rate obtained from the full dispersion (\ref{DispersionRelation}), while the colored curves show the analytical maximum growth rates derived in Section~\ref{sec:Derivation}. The orange dash-dotted curve, red solid curve, cyan dashed curve, and blue dotted curve correspond to the small-$\tilde{\theta}$ approximation in Equation~(\ref{small_theta_PDI}), the PDI approximation in Equation~(\ref{eq:Gmax}), the transition-regime approximation in Equation~(\ref{Transition regime}), and the beat-instability approximation in Equation~(\ref{Gamma_Beat}), respectively. The horizontal axis is logarithmic for $10^{-2}<\tilde{\theta}<1$ and linear for $1<\tilde{\theta}<\tilde{\theta}_{\rm max}\approx1.23$.}
}
\label{fig6}
\end{figure*}

\section{Comparison between analytical solutions and numerical solutions} \label{sec:Comparison}


We compare the analytical maximum growth rates derived in Section~\ref{sec:Derivation} with those numerically obtained from the CGL-based dispersion relation (\ref{DispersionRelation}) over a wide parameter range. Figure~\ref{Fig4} first illustrates how the numerical and analytical maximum growth rates are compared for a representative parameter set, $\xi=3$ and $\hat{B}_{\perp}^{2}=0.01$, which corresponds to the orange curves in Figure~\ref{Fig5}(b). The thick solid curve represents the numerical maximum growth rate, while the dash-dotted curve, solid curve, dashed curve, and dotted curve represent the small-$\tilde{\theta}$, PDI, transition-regime, and beat-instability analytical approximations, respectively. Figure~\ref{Fig5} then extends this comparison to $\xi=0.1$, $3$, and $5$ for $\hat{B}_{\perp}^{2}=0.005$, $0.01$, $0.1$, and $0.5$, using the same plotting conventions as in Figure~\ref{Fig4}. Both figures show the maximum growth rates as functions of $\beta_{\parallel}$ over the range $10^{-4}\leq\beta_{\parallel}\leq10^{2}$. The overall plotting style follows that of Figure~6 in \citet{Tenerani2017}; however, in contrast to their study, we extend the $\beta_{\parallel}$ range down to $10^{-4}$ to examine the agreement between analytical and numerical solutions in the low-$\beta_{\parallel}$ regime.

The numerical results recover the trends previously reported by \citet{Tenerani2017} and \citet{saguchi2026}: at lower values of $\beta_{\parallel}$, the maximum growth rate \modhs{depends} only weakly \modhs{on} $\xi$, whereas at \modhs{higher values it tends to} increase with increasing $\xi$. \modhs{Our analytical expressions reproduce the parameter dependence well within their respective regimes, particularly at small pump-wave amplitudes.} \modhs{The detailed parameter dependence of the numerical maximum growth rate has already been extensively investigated by \citet{Tenerani2017}. We therefore refer the reader to that study for a comprehensive discussion of the parameter dependence and focus here on assessing the accuracy and range of validity of our analytical expressions for the maximum growth rate.} 

Figure~\ref{Fig5} shows that, for smaller pump-wave amplitudes, particularly $\hat{B}_{\perp}^{2}=0.005$ and $0.01$, the analytical estimates generally agree well with the numerically obtained maximum growth rates within their respective ranges of applicability. As $\hat{B}_{\perp}^{2}$ increases, the discrepancy between the analytical and numerical results becomes larger, as expected from the small-amplitude assumption used in the derivation.

\modhs{To demonstrate how the applicability of the four analytical expressions for the maximum growth rate is naturally organized by $\tilde{\theta}$, Figure~\ref{fig6} compares the numerical and analytical maximum growth rates as functions of $\tilde{\theta}$ over the range $10^{-2}\leq\tilde{\theta}\leq1.23$ for $\xi=3$ and $\hat{B}_{\perp}^{2}=0.01$. The upper end of this range is set by the asymptotic value of $\tilde{\theta}$ in the limit $\beta_{\parallel}\to\infty$. From Equation~(\ref{eq:tilde_theta}),
\begin{equation}
    \lim_{\beta_{\parallel}\to\infty}\tilde{\theta}
    =
    \left[
    \frac{3}{\xi-1}
    \left(
    1+\frac{\hat{B}_{\perp}^{2}\xi}{3}
    \right)
    \right]^{1/2}.
\end{equation}
For $\xi=3$ and $\hat{B}_{\perp}^{2}=0.01$, this gives
\begin{equation}
    \lim_{\beta_{\parallel}\to\infty}\tilde{\theta}
    =
    \sqrt{\frac{3}{2}(1.01)}
    \approx 1.2309.
\end{equation}
Since $\beta_{\parallel}$ and $\tilde{\theta}$ are in one-to-one correspondence for fixed $\xi=3$ and $\hat{B}_{\perp}^{2}=0.01$, Figure~\ref{fig6} shows the same parameter case as Figure~\ref{Fig4}, but with $\tilde{\theta}$ as the horizontal axis. This case is also represented by the orange curves in Figure~\ref{Fig5}(b). We choose this parameter set as a representative case in which all four analytical expressions can be examined. 
Note that although $\tilde{\theta}$ is useful for classifying the instability regimes, the maximum growth rate and the occurrence of the beat instability are not
determined by $\tilde{\theta}$ alone, as already illustrated in Figure~\ref{fig:Contours}.
Therefore, the curves shown in Figure~\ref{fig6}
can differ for other values of $\xi$ and
$\hat{B}_{\perp}^{2}$, as can be inferred from Figure~\ref{Fig5}.

At small $\tilde{\theta}$, the numerical maximum growth rate becomes nearly constant, and the small-$\tilde{\theta}$ analytical expression in Equation~(\ref{small_theta_PDI}) reproduces this behavior. The PDI analytical expression in Equation~(\ref{eq:Gmax}) increasingly overestimates the maximum growth rate as $\tilde{\theta}$ decreases toward zero, but agrees well with the numerical results over an intermediate range of $0<\tilde{\theta}<1$. Near $\tilde{\theta}=1$, the PDI analytical expression tends to zero as $\tilde{\theta}\to1^{-}$, while the beat-instability analytical expression in Equation~(\ref{Gamma_Beat}) diverges as $\tilde{\theta}\to1^{+}$. These behaviors reflect the breakdown of the corresponding approximations near the transition. The transition-regime analytical expression in Equation~(\ref{Transition regime}) agrees well with the numerical results around $\tilde{\theta}=1$. For $\tilde{\theta}>1$, the agreement between the numerical results and the beat-instability analytical expression improves as $\tilde{\theta}$ increases away from unity, although the analytical expression remains slightly above the numerical results throughout the range shown. Taken together, these results illustrate the complementary ranges of validity of the four analytical expressions.}

\section{Analytical explanation of the instability thresholds
in the CGL model}
\label{section: Analytical Explanation}

By numerically solving the dispersion relation
(\ref{DispersionRelation}),
\citet{Tenerani2017} showed that the maximum growth rate,
$\gamma_{\max}/\omega_0$, remains nonzero even for
$\beta_{\parallel}\gg1$ when $\xi>2.67$.
Here, we provide an analytical explanation for this
behavior and derive a more general instability threshold
based on the analytical expressions for the maximum
growth rate obtained in Section~\ref{sec:Derivation}.

As shown in Sections~\ref{Transition_regime} and \ref{Beat_regime}, the condition $F(\beta_{\parallel}, \xi, \hat{B}_{\perp})>0$
is required for a positive maximum growth rate in the
transition and beat-instability regimes.
Substituting the definition of $\tilde{\beta}$ into
$F=C-B+AB-CD$, we obtain
\begin{equation}
\begin{aligned}
F&=
\frac{\hat{B}_{\perp}^{2} \Big[
\beta_{\parallel}^2\xi(3\xi-8)+2\beta_{\parallel}(1+\hat{B}_{\perp}^2)(3\xi-4)
+4(1+\hat{B}_{\perp}^2)^2
\Big] }
{\left[2(1+\hat{B}_{\perp}^2)
+\beta_{\parallel}(\xi-1)\right]^2}.
\end{aligned}
\label{eq:F_explicit_beta}
\end{equation}
The condition $F=0$ is equivalent to setting the
expression in square brackets in the numerator of
Equation~(\ref{eq:F_explicit_beta}) equal to zero.
The existence of a positive root depends on the
sign of the coefficient of $\beta_{\parallel}^2$,
i.e., $\operatorname{sgn}\left[\xi(3\xi-8)\right]$,
which changes at $\xi=8/3$.

In the case of $0<\xi<8/3$, from the relation between the roots and coefficients of the quadratic equation, the product of the two roots ($\beta_{\parallel,1}$ and $\beta_{\parallel,2}$) is given by
\begin{equation}
\beta_{\parallel,1}\beta_{\parallel,2}
=
\frac{4(1+\hat{B}_{\perp}^2)^2}{\xi(3\xi-8)}
<0.
\end{equation}
Thus, one root is positive and the other is negative.
Since $\beta_{\parallel}>0$ is physically required,
we take the positive root, which defines the
critical parallel plasma beta as
\begin{equation}
\beta_{\parallel,c}(\xi,\hat{B}_{\perp})
=
\frac{4(1+\hat{B}_{\perp}^2)}
{4-3\xi+\sqrt{16+8\xi-3\xi^2}}.
\label{eq:critical_beta}
\end{equation}
For a finite-amplitude pump wave in a firehose-stable
plasma, the condition $F>0$ is satisfied if and only if
$\beta_{\parallel}<\beta_{\parallel,c}$.
For $\xi\geq8/3$, on the other hand, $F>0$ is satisfied
for any finite $\beta_{\parallel}>0$.

We first consider the high-$\beta_{\parallel}$ limit.
For $\xi>1$, we have
$\tilde{\beta}\to3/(\xi-1)$ as
$\beta_{\parallel}\to\infty$.
In this limit, Equation~(\ref{eq:F_explicit_beta})
reduces to
\begin{equation}
\lim_{\beta_{\parallel}\to\infty}F
=
\hat{B}_{\perp}^2
\frac{\xi(3\xi-8)}{(\xi-1)^2}.
\label{eq:F_high_beta}
\end{equation}
For $\hat{B}_{\perp}>0$, the positivity of this
limiting value therefore requires
\begin{equation}
\xi>\xi_c\equiv\frac{8}{3}\approx2.67.
\label{eq:critical_xi}
\end{equation}
Notably, the critical temperature anisotropy $\xi_c$
is independent of the pump-wave amplitude.
This result provides an analytical explanation for
the critical temperature anisotropy reported by
\citet{Tenerani2017}.

We next consider the limit of strong parallel
temperature anisotropy ($\xi\to0^+$).
In this limit, Equation~(\ref{eq:critical_beta})
reduces to
\begin{equation}
\lim_{\xi\to0^+}\beta_{\parallel,c}
=
\frac{1+\hat{B}_{\perp}^2}{2}.
\label{eq:critical_beta_small_xi}
\end{equation}
Unlike the critical temperature anisotropy
$\xi_c=8/3$, this critical parallel plasma beta
depends on the pump-wave amplitude.

Interestingly, in the limit $\xi\to0^+$,
the boundary $F=0$ coincides with the boundary
$\tilde{\theta}=1$.
From Equation~(\ref{eq:tilde_theta}), the latter
boundary is given by
\begin{equation}
\left.\beta_{\parallel}\right|_{\tilde{\theta}=1}
=
\frac{2(1+\hat{B}_{\perp}^2)}
{4+\xi(\hat{B}_{\perp}^2-1)}.
\end{equation}
Thus, we obtain
\begin{equation}
\begin{aligned}
\lim_{\xi\to0^+}
\left.\beta_{\parallel}\right|_{\tilde{\theta}=1}
&=
\lim_{\xi\to0^+}\beta_{\parallel,c}\\
&=\frac{1+\hat{B}_{\perp}^2}{2}.
\end{aligned}
\end{equation}

As shown in Section~\ref{Beat_regime}, the beat instability requires both $\tilde{\theta}>1$ and $F>0$.
For small positive $\xi$ satisfying $0<\xi<8/3$, these
conditions correspond to
\begin{equation}
\left.\beta_{\parallel}\right|_{\tilde{\theta}=1}
<
\beta_{\parallel}
<
\beta_{\parallel,c}.
\end{equation}
Consequently, the parameter region satisfying
both conditions vanishes as $\xi\to0^+$,
indicating that only PDI can occur among the parametric instabilities in this small-$\xi$ limit.

Furthermore, from Equation~(\ref{eq:vA_tilde}),
the firehose-instability threshold is given by
\begin{equation}
\left.\beta_{\parallel}\right|_{\tilde{v}_a=0}
=
\frac{2(1+\hat{B}_{\perp}^2)}{1-\xi}.
\end{equation}
Therefore, we obtain
\begin{equation}
\lim_{\xi\to0^+}
\frac{\beta_{\parallel,c}}
{\left.\beta_{\parallel}\right|_{\tilde{v}_a=0}}
=\frac{1}{4}.
\end{equation}
In other words, in the limit of strong parallel
temperature anisotropy, the upper limit of
$\beta_{\parallel}$ for PDI corresponds to
one-quarter of the firehose-instability threshold.
This corresponds to the stable region between the
parametric-instability and firehose-instability regimes
at small $\xi$ in Figure~\ref{fig:Contours}.

Taken together, the results in the high-$\beta_{\parallel}$ and small-$\xi$ limits provide an analytical explanation for the onset condition of the instability shown in Figure~\ref{fig:Contours}, demonstrating that temperature anisotropy not only modifies the maximum growth rates of parametric instabilities but also constrains their onset in the CGL model.

\begin{figure*}[t]
\centering
\includegraphics[
    width=0.95\textwidth
]{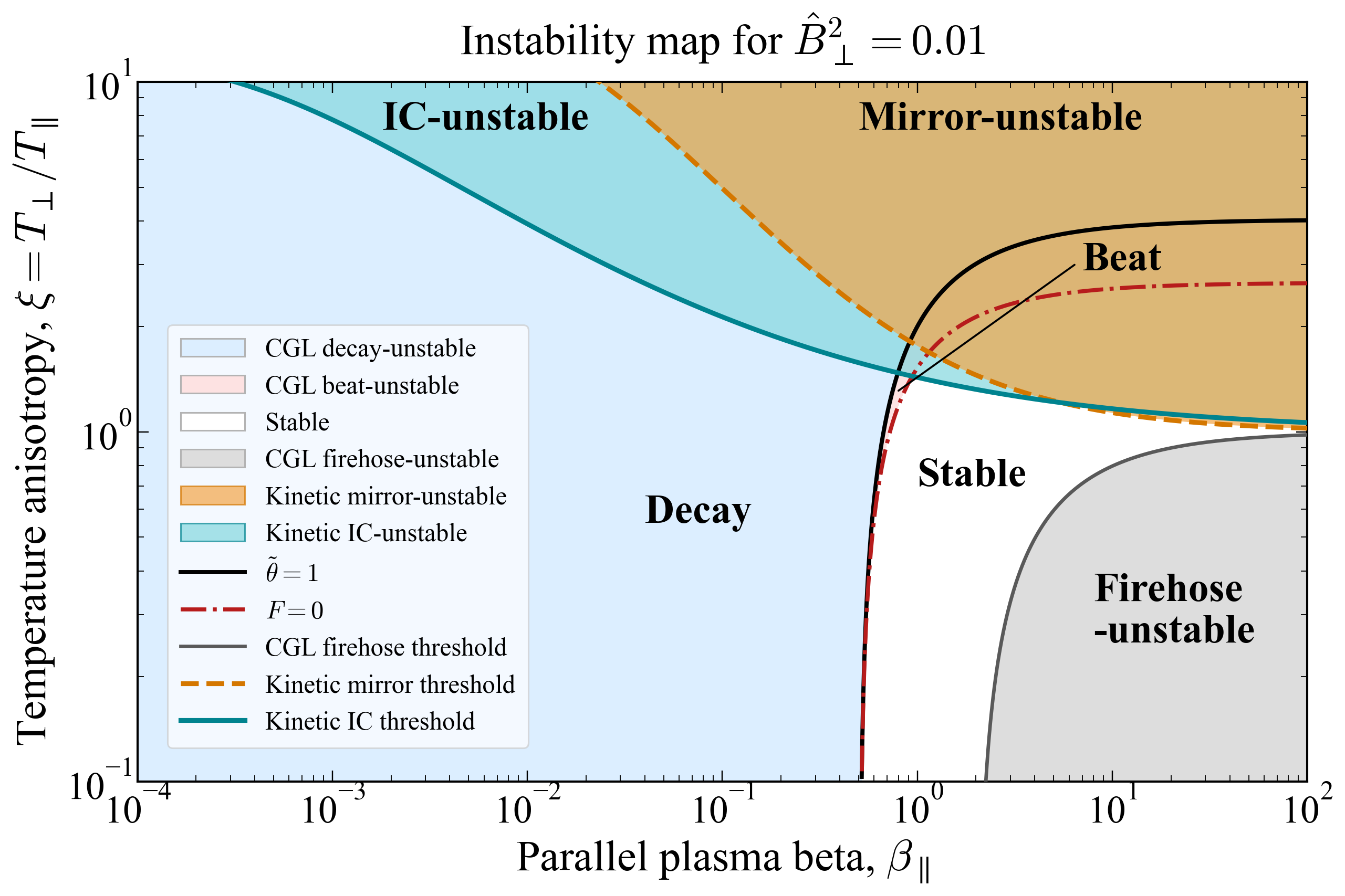}

\caption{
Instability map in the $(\beta_{\parallel},\xi)$
parameter space for $\hat{B}_{\perp}^{2}=0.01$.
The light-blue and light-red regions indicate the
CGL decay- and beat-instability regions, respectively,
classified by $\tilde{\theta}<1$ and $\tilde{\theta}>1$
under the condition $F>0$.
The white region indicates that no instability occurs, while the gray region corresponds
to the CGL firehose-unstable regime.
The black solid and red dash-dotted curves represent
$\tilde{\theta}=1$ and $F=0$, respectively.
The orange dashed and teal solid curves indicate
the proton mirror- and ion-cyclotron-instability
thresholds, respectively, obtained from
\citet{Hellinger2006}.
The orange and teal shading indicates
the parameter regions exceeding the corresponding
kinetic instability thresholds.
}
\label{fig:KineticInstabilityMap}
\end{figure*}

    \section{Limitations and Future Perspectives}
    \label{section: Limitations}

    In this study, we derive analytical maximum growth rates from the CGL-based dispersion relation (\ref{DispersionRelation}), without including additional physical effects such as solar-wind expansion and acceleration \citep[e.g.,][]{ShodaYokoyamaSuzuki2018a}, dispersive effects \citep[e.g.,][]{WongGoldstein1986, Hamabata1993b}, multi-dimensional effects \citep[e.g.,][]{VinasGoldstein1991b}, and kinetic effects \citep[e.g.,][]{NariyukiHada2006}.
    These effects can modify the growth rate of the parametric instabilities.
    In particular, extensions of the CGL model incorporating FLR corrections have been developed in previous studies \citep[e.g.,][]{Hamabata1993b, Hunana2019Part1}, while the effects of plasma expansion have also been incorporated into the CGL framework \citep{EcheverriaVeas2024}. By applying a similar analytical procedure to such extended models, it may be possible to obtain corresponding analytical maximum growth rates that include these additional effects. 


\modhs{
An additional limitation of the present analysis is
that kinetic microinstabilities, such as the
ion-cyclotron and mirror instabilities, are not
taken into account.
In the solar wind, perpendicular temperature
anisotropy is constrained by these instabilities,
particularly the mirror instability
\citep[e.g.,][]{Hellinger2006, Bale2009}.
Figure~\ref{fig:KineticInstabilityMap} compares the
CGL decay- and beat-instability regions with the
proton mirror- and ion-cyclotron-instability
thresholds obtained from \citet{Hellinger2006}
for $\gamma_{\max}=10^{-3}\Omega_p$, where $\Omega_p$ is the proton cyclotron angular frequency.
For this comparison, the CGL parameters
$\beta_{\parallel}$ and $\xi$ are identified with
the proton parallel beta $\beta_{\parallel p}$
and temperature anisotropy
$T_{\perp p}/T_{\parallel p}$, respectively.
The kinetic threshold fits were originally obtained
for $0.01<\beta_{\parallel p}<30$ and are
extrapolated outside this range in the figure.
As shown in Figure~\ref{fig:KineticInstabilityMap},
most of the beat-instability regime lies within
the mirror-unstable region.
This is particularly relevant to the
high-$\beta_{\parallel}$ regime discussed in
Section~\ref{section: Analytical Explanation},
for which a finite maximum growth rate persists
at $\xi\gtrsim2.67$:
such states with strong perpendicular temperature
anisotropy are expected to be unstable to the
mirror instability.
Kinetic simulations show that the mirror instability
can reduce and regulate the perpendicular temperature
anisotropy \citep{Kunz2014, Hellinger2017},
making it difficult to sustain the strongly
anisotropic background conditions required for
the beat instability to grow.
Thus, although the CGL-based dispersion relation
formally predicts the beat instability in this regime,
it may be difficult for the beat instability to develop
in the solar wind.
}

As in the ideal-MHD case considered by
\citet{JayantiHollweg1993}, the discrepancy between
numerical and analytical maximum growth rates becomes
larger as $\hat{B}_{\perp}^2$ approaches unity, reflecting
the breakdown of the small-amplitude approximation
for the pump wave.
To our knowledge, even in the ideal-MHD formulation,
analytical expressions for the maximum growth rate
valid for $\hat{B}_{\perp}^2\sim1$ have not yet been derived.
Therefore, deriving corresponding analytical expressions
in the CGL model beyond the small-amplitude limit
is expected to be challenging.
Nevertheless, the original dispersion relation
(\ref{DispersionRelation}) retains the full dependence
on the pump-wave amplitude and can be numerically solved
without assuming $\hat{B}_{\perp}^2\ll1$.
In the context of the solar wind, conditions with
$\hat{B}_{\perp}^2\sim1$ are observed in the
low-frequency range (e.g., \citealt{Matteini2018}),
motivating the development of computationally efficient
estimates of the maximum growth rate beyond the
small-amplitude limit.
One promising approach is to construct a surrogate
model trained on numerical maximum growth rates
obtained by solving the dispersion relation over
a broad range of
$(\beta_{\parallel},\xi,\hat{B}_{\perp})$.
Rather than directly fitting the numerical maximum
growth rates, the analytical expressions derived in
this study could be used as a physics-based baseline,
with the surrogate model learning the corrections
associated with finite pump-wave amplitudes.
Such a model could be constrained to recover the
appropriate analytical expressions in the small-amplitude
limit while accounting for the regime dependence of
the finite-amplitude corrections.
The resulting surrogate model could facilitate the rapid evaluation of maximum growth rates over a wider range of
solar-wind conditions, particularly in applications
to large spacecraft datasets and solar-wind models.

\section{Conclusion and Summary}
\label{sec:Conclusion}

\begin{deluxetable*}{lcccc}
\tablecaption{
Summary of the analytical maximum growth rates
and their applicability in the CGL model.
\label{tab:growth_rates}
}
\tablewidth{0pt}
\tabletypesize{\small}
\tablehead{
\colhead{Regime} &
\colhead{Applicability} &
\colhead{\makecell{Additional instability\\condition}} &
\colhead{Maximum growth rate $\hat{\gamma}_{\max}$} &
\colhead{Equation}
}
\startdata
Small-$\tilde{\theta}$ PDI
&
$\tilde{\theta}<\tilde{\theta}_{*}\simeq\displaystyle\frac{1}{3}\hat{B}_{\perp}^{2/3}$
&
None
&
$\displaystyle
\frac{\sqrt{3}}{2}C^{1/3}$
&
(\ref{small_theta_PDI})
\\[12pt]
PDI
&
\makecell{
$\tilde{\theta}_{*}<\tilde{\theta}<1$ \\
(not too close to $1$)
}
&
None
&
$\displaystyle
\frac{\hat{B}_{\perp}}{2}
\tilde{\theta}^{-1/2}
\frac{\sqrt{1-\tilde{\theta}}}{1+\tilde{\theta}}
E^{1/2}$
&
(\ref{eq:Gmax})
\\[12pt]
Transition
&
$\tilde{\theta}\approx1$
&
$F>0$ if $\tilde{\theta}>1$
&
$\displaystyle
\frac{F^{1/2}[S-(\tilde{\theta}-1)]}{8S^{1/2}}$
&
(\ref{Transition regime})
\\[12pt]
Beat instability
&
\makecell{
$\tilde{\theta}>1$ \\
(not too close to $1$)
}
&
$F>0$
&
$\displaystyle
\frac{F^{3/2}}{4\sqrt{2}(A-1)^{3/2}}$
&
(\ref{Gamma_Beat})
\enddata
\tablecomments{
All analytical expressions are derived in the
small-amplitude limit $0<\hat{B}_{\perp}^{2}\ll1$
and generally agree well with numerical solutions
within their respective regimes for
$\hat{B}_{\perp}^{2}\lesssim0.01$.
The coefficients $A$, $B$, $C$, and $D$
are defined in
Equations~(\ref{eq:Adef})--(\ref{eq:Ddef}), with
$A=\tilde{\theta}^{2}$,
$E=(1-D)C/\hat{B}_{\perp}^{2}$,
$F=C-B+AB-CD$, and
$S=[F+(\tilde{\theta}-1)^2]^{1/2}$.
The approximate crossover between the
small-$\tilde{\theta}$ and PDI approximations
is given by
$\tilde{\theta}_{*}\simeq\hat{B}_{\perp}^{2/3}/3$
(Equation~\ref{eq:small_theta_crossover_approx}).
No additional instability condition is required
for $\tilde{\theta}\leq1$, whereas the occurrence
of parametric instability for $\tilde{\theta}>1$
additionally requires $F>0$.
The ranges of applicability are intended as
qualitative guidelines.
See Figures~\ref{Fig5} and \ref{fig6}
for comparisons with numerical solutions.
}
\end{deluxetable*}

In this study, we clarified the regimes of parametric instabilities in the CGL model and derived analytical maximum growth rates in each regime. Our main findings are summarized as follows:

\begin{enumerate}

\item \textit{Classification of parametric instabilities into several regimes by $\tilde{\theta}=\tilde{c}_{s}/\tilde{v}_{a}$ in the CGL model.}
The ratio of the compressive to Alfv\'enic phase speed, $\tilde{\theta}=\tilde{c}_{s}/\tilde{v}_{a}$, provides a useful parameter for classifying the parametric instability.
The regimes $\tilde{\theta}\approx0$, $\tilde{\theta}<1$, $\tilde{\theta}\approx 1$, and $\tilde{\theta}>1$ correspond to the small-$\tilde{\theta}$ asymptotic PDI regime, the PDI regime, the transition regime from PDI to the beat instability, and the beat instability regime, respectively.
\modhs{In particular, the beat instability requires both $\tilde{\theta}>1$ and $F>0$.}

\modhs{
\item \textit{Derivation and validation of the analytical maximum growth rates in each regime in the CGL model.}
By expanding the CGL-based dispersion relation around the relevant resonance points, we derived analytical maximum growth rates for the small-$\tilde{\theta}$, PDI, transition regime, and beat-instability regimes. The analytical expressions explicitly expose their dependence on the local plasma parameters $(\beta_{\parallel},\xi)$ and the normalized pump-wave amplitude $\hat{B}_{\perp}$. Comparison with numerical solutions of the dispersion relation over broad parameter ranges shows that the analytical expressions reproduce the numerical maximum growth rates reasonably well within their corresponding regimes for $\hat{B}_{\perp}^{2}\lesssim0.01$. For practical use, Table~\ref{tab:growth_rates}
summarizes the four analytical expressions for the maximum growth rate, their respective ranges of applicability, and additional instability conditions.

\item \textit{Analytical explanation for the nonzero maximum growth rate in the high-$\beta_{\parallel}$ limit when $\xi>8/3$.}
We analytically explained why the maximum growth rate can remain nonzero in the limit $\beta_{\parallel}\rightarrow\infty$ when the perpendicular temperature anisotropy satisfies $\xi>8/3$, as previously found numerically by \citet{Tenerani2017}. The threshold follows from the condition $F(\beta_{\parallel},\xi,\hat{B}_{\perp})>0$, where $F=C-B+AB-CD$ is a combination of coefficients associated with several coupling terms in the dispersion relation and also appears in the analytical expression for the beat-instability maximum growth rate. This suggests that the threshold $\xi_c=8/3\approx2.67$ reflects the condition under which the beat-type coupling starts to become effective.
}
\end{enumerate}

\modhs{
These analytical expressions provide a practical and computationally efficient way to estimate the maximum growth rate without numerically solving the dispersion relation over a range of wavenumbers. More importantly, they provide physical insight into the regime structure and parameter dependence of parametric instabilities that is not apparent from numerical solutions of the dispersion relation alone.

Within its range of validity, this framework may facilitate systematic applications to large spacecraft datasets and solar-wind model outputs, because the instability regime and the maximum growth rate can be evaluated directly from local plasma parameters without repeatedly solving the dispersion relation over a range of wavenumbers. Such applications could help characterize how parametric instabilities vary across different solar-wind conditions and provide a basis for extending the present analysis to models incorporating additional physical effects.
}


\begin{acknowledgments}
This work was financially supported by the WISE program for Sustainability in the Dynamics Earth (SyDE), Tohoku University. The work of Y. Kawazura is supported by JSPS KAKENHI grant 25K00975. Y. Katoh is supported by JSPS KAKENHI grant No. JP23H05429 and JP25K24550.

\par\medskip
\noindent\textbf{AI Disclosure.}
During the research process and the preparation
of this manuscript, the authors used ChatGPT
(OpenAI, GPT-5.6, 6, and 6.2 series) to assist with
analytical calculations, verification of
mathematical derivations, development and
debugging of Python codes for numerical analysis,
visualization of the results, and improvement
of the manuscript text.
The authors critically reviewed and verified
the AI-assisted outputs, including the
mathematical derivations, numerical
implementations, figures, and manuscript text,
and take full responsibility for the scientific
accuracy, integrity, and originality of this work.
\end{acknowledgments}

\begin{contribution}

H. Saguchi led the analysis and manuscript preparation. W. Ishizaki, Y. Kawazura, and Y. Katoh provided valuable discussions and feedback and reviewed the entire manuscript. 


\end{contribution}

%

\appendix

\section{Variables for derivation of the maximum growth rates}

We show variables for derivation in the section \ref{sec:Derivation}, such as V, W, X, Y, Z, $\hat{\omega}^2$, $
\hat{k}^2$, $C\hat{k}^2 Z$, $-B\hat{\omega}^2 Y$, and $(AB-CD) \hat{k}^2 Y$.

\subsection{PDI: $0<\tilde{\theta}<1$}
Regarding RHS,
\begin{equation}
\begin{aligned}
    V & = \hat{\omega}^{2}-A\,\hat{k}^{2} \\
      &= \cancel{[\hat{\omega_{1}}^{2}-A\,\hat{k}_{1}^{2}]} + 2(\hat{\omega}_{1}\delta{\hat{\omega}}-A\hat{k}_{1}\delta{\hat{k}}) +[\delta{\hat{\omega}^2 -A\delta{\hat{k}^2}]} \\
      & \sim 2(\hat{\omega}_{1}\delta{\hat{\omega}}-A\hat{k}_{1}\delta{\hat{k}}) + \mathcal{O}(\hat{B}_{\perp}^2)
\end{aligned}
\end{equation}

\begin{equation}
\begin{aligned}
W &= (\hat{\omega}-\hat{k}) \\
& \sim (\hat{\omega}_{1}-\hat{k}_{1}+\delta{\hat{\omega}}-\delta{\hat{k}}) \\
& \sim \mathcal{O}(1)+\mathcal{O}(\hat{B}_{\perp})
\end{aligned}
\end{equation}

\begin{equation}
\begin{aligned}
X &= (\hat{\omega}+\hat{k})^{2}-4 \\
  &= \cancel{[(\hat{\omega}_{1}+\hat{k}_{1})^2-4]}
   + [2(\hat{\omega}_{1}+\hat{k}_{1})(\delta\hat{\omega}+\delta\hat{k})]
   + (\delta\hat{\omega}+\delta\hat{k})^2 \\
  &\sim 4(\delta\hat{\omega}+\delta\hat{k}) + \mathcal{O}(\hat{B}_{\perp}^2)
\end{aligned}
\end{equation}

In terms of LHS, we assume that $ A \sim \mathcal{O}(1), \ B \sim \mathcal{O}(\hat{B}_{\perp}^2), \ C \sim \mathcal{O}(\hat{B}_{\perp}^2), \ D \sim \mathcal{O}(1), \ AB-CD \sim \mathcal{O}(\hat{B}_{\perp}^2)$, and then
\begin{equation}
    Y(\hat{\omega}_{1},\hat{k}_1) = Z(\hat{\omega}_{1}, \hat{k}_{1}) = \frac{2(1-\tilde{\theta})^2}{(1+\tilde{\theta})^2}
\end{equation}
\begin{equation}
    \hat{\omega}_{1}^2 = \frac{4\tilde{\theta}^2}{(1+\tilde{\theta})^2} 
\end{equation}
\begin{equation}
    \hat{k}_{1}^2 = \frac{4}{(1+\tilde{\theta})^2}
\end{equation}
\begin{equation}
    \hat{k}_{1}^2 Z(\hat{\omega}_{1},\hat{k}_1) = \hat{k}_{1}^2 Y(\hat{\omega}_{1},\hat{k}_1) = \frac{8(1-\tilde{\theta})^2}{(1+\tilde{\theta})^4}
\end{equation}
\begin{equation}
    \hat{\omega}_{1}^2 Y(\hat{\omega}_{1},\hat{k}_1) = \frac{8\tilde{\theta}^2(1-\tilde{\theta})^2}{(1+\tilde{\theta})^4}
\end{equation}




\subsection{Transition regime: $\tilde{\theta} \sim 1$}
Variables in this regime are as follows:
\begin{equation}
\begin{aligned}
V &= \hat{\omega}^2 - A \hat{k}^2 \\
&=(1+\delta{\hat{\omega}})^2-\tilde{\theta}^2(1+\delta{\hat{k}})^2 \\
&=(1+\delta{\hat{\omega}})^2-\{1 + 2(\tilde{\theta} - 1) + (\tilde{\theta} - 1)^{2}\}(1+\delta{\hat{k}})^{2}  \\
&= 1 + 2 \delta{\hat{\omega}} + \delta{\hat{\omega}}^{2} -\{1 + 2(\tilde{\theta} - 1) + (\tilde{\theta} - 1)^{2}\}(1 + 2\delta\hat{k} + \delta{\hat{k}}^{2})  \\
&= 2(1 - \tilde{\theta}) + 2(\delta{\hat{\omega}} - \delta{\hat{k}}) + \delta{\hat{\omega}}^{2} - \delta{\hat{k}}^{2} -4(\tilde{\theta} - 1)\delta{\hat{k}} - (\tilde{\theta} - 1)^{2} -2(\tilde{\theta} - 1)\delta{\hat{k}}^{2} -2(\tilde{\theta} - 1)^{2} \delta{\hat{k} - (\tilde{\theta} - 1)^{2} \delta{\hat{k}}^{2}} \\
& \sim 2(1-\tilde{\theta})+2(\delta{\hat{\omega}-\delta{\hat{k}}}) + \delta{\hat{\omega}^2}-\delta{\hat{k}}^2-4(\tilde{\theta}-1)\delta{\hat{k}} - (\tilde{\theta} - 1)^{2} + \mathcal{O}(\hat{B}_{\perp}^{3}) \\
&\sim \mathcal{O}(\hat{B}_{\perp})+\mathcal{O}(\hat{B}_{\perp}^2) + \mathcal{O}(\hat{B}_{\perp}^{3})
\end{aligned}
\end{equation}

\begin{equation}
    W = \hat{\omega}-\hat{k} = \delta{\hat{\omega}-\delta{\hat{k}}} \sim \mathcal{O}(\hat{B}_{\perp}) 
\end{equation}

\begin{equation}
\begin{aligned}
    X &= (\hat{\omega}+\hat{k})^2 - 4 \\
    &= (2+\delta{\hat{\omega}}+\delta{\hat{k}})^2 - 4 \\
    &=4(\delta\hat{\omega}+\delta{\hat{k}})+(\delta{\hat{\omega}+\delta{\hat{k}}})^2 \\
    & \sim \mathcal{O}(\hat{B}_{\perp}) + \mathcal{O}(\hat{B}_{\perp}^2)
\end{aligned}
\end{equation}

\begin{equation}
\begin{aligned}
    Y &= (\hat{k}^2 + 1)\hat{\omega} + \hat{k}(\hat{k}^2 - 3) \\
    & \sim 2(\delta{\hat{\omega}} + \delta{\hat{k}}) + (2 \delta{\hat{\omega}}\delta{\hat{k}}+4\delta{\hat{k}}^2) \\ 
    & \sim \mathcal{O}(\hat{B}_{\perp}) + \mathcal{O}(\hat{B}_{\perp}^2)
\end{aligned}
\end{equation}

\begin{equation}
\begin{aligned}
    Z & \sim 2(\delta{\hat{\omega}} + \delta{\hat{k}}) + (2 \delta{\hat{\omega}}\delta{\hat{k}}+4\delta{\hat{\omega}}^2) \\
    & \sim \mathcal{O}(\hat{B}_{\perp}) + \mathcal{O}(\hat{B}_{\perp}^2)
\end{aligned}
\end{equation}

\begin{equation}
    \begin{aligned}
        \hat{\omega}^2 &= (1 + \delta{\hat{\omega}})^2 \\
        & \sim 1 + 2\delta{\hat{\omega}} + \mathcal{O}(\hat{B}_{\perp}^2)
    \end{aligned}
\end{equation}

\begin{equation}
    \begin{aligned}
        \hat{k}^2 &= (1 + \delta{\hat{k}})^2 \\
        & \sim 1 + 2\delta{\hat{k}} + \mathcal{O}(\hat{B}_{\perp}^2)
    \end{aligned}
\end{equation}

\begin{equation}
\begin{aligned}
    &C\hat{k}^2Z \\
    &\sim C \left[2(\delta{\hat{\omega}} + \delta{\hat{k}}) + (4\delta{\hat{\omega}}^2 + 6 \delta{\hat{\omega}}\delta{\hat{k}}+4\delta{\hat{k}}^2) \right] + \mathcal{O}(\hat{B}_{\perp}^5)
\end{aligned}
\end{equation}

\begin{equation}
\begin{aligned}
    &-B\hat{\omega}^2Y \\
    &\sim -B \left[2(\delta{\hat{\omega}} + \delta{\hat{k}}) + (4\delta{\hat{\omega}}^2 + 6 \delta{\hat{\omega}}\delta{\hat{k}}+4\delta{\hat{k}}^2) \right] + \mathcal{O}(\hat{B}_{\perp}^5)
\end{aligned}
\end{equation}

\begin{equation}
\begin{aligned}
    &(AB-CD)\hat{k}^2Y \\
    & \sim (AB-CD) \left[2(\delta{\hat{\omega}} + \delta{\hat{k}}) + ( 6 \delta{\hat{\omega}}\delta{\hat{k}}+8\delta{\hat{k}}^2) \right] + \mathcal{O}(\hat{B}_{\perp}^5)
\end{aligned}
\end{equation}

\subsection{Beat Instability: $1<\tilde{\theta}$}
Variables in this regime are as follows:

\begin{equation}
    \begin{aligned}
        V
        &= \hat{\omega}^{2}-A\hat{k}^{2} \\
        &= (1+\delta\hat{\omega})^{2}-A(1+\delta\hat{k})^{2} \\
        &= (1-A)+2\delta\hat{\omega}-2A\delta\hat{k}
        +\delta\hat{\omega}^{2}-A\delta\hat{k}^{2}
    \end{aligned}
\end{equation}

\begin{equation}
    \begin{aligned}
        W
        &= \hat{\omega}-\hat{k} \\
        &= \delta\hat{\omega}-\delta\hat{k}
    \end{aligned}
\end{equation}

\begin{equation}
    \begin{aligned}
        X
        &= (\hat{\omega}+\hat{k})^{2}-4 \\
        &= (2+\delta\hat{\omega}+\delta\hat{k})^{2}-4 \\
        &= 4(\delta\hat{\omega}+\delta\hat{k})
        +\delta\hat{\omega}^{2}
        +2\delta\hat{\omega}\delta\hat{k}
        +\delta\hat{k}^{2}
    \end{aligned}
\end{equation}

\begin{equation}
    \begin{aligned}
        \hat{\omega}^{2}
        &= (1+\delta\hat{\omega})^{2} \\
        &= 1+2\delta\hat{\omega}+\delta\hat{\omega}^{2}
    \end{aligned}
\end{equation}

\begin{equation}
    \begin{aligned}
        \hat{k}^{2}
        &= (1+\delta\hat{k})^{2} \\
        &= 1+2\delta\hat{k}+\delta\hat{k}^{2}
    \end{aligned}
\end{equation}

\begin{equation}
    \begin{aligned}
        Y
        &= (\hat{k}^{2}+1)\hat{\omega}+\hat{k}(\hat{k}^{2}-3) \\
        &= 2(\delta\hat{\omega}+\delta\hat{k})
        +2\delta\hat{\omega}\delta\hat{k}
        +4\delta\hat{k}^{2}
        +\delta\hat{\omega}\delta\hat{k}^{2}
        +\delta\hat{k}^{3}
    \end{aligned}
\end{equation}

\begin{equation}
    \begin{aligned}
        Z
        &= \hat{\omega}^{3}+\hat{\omega}^{2}\hat{k}-3\hat{\omega}+\hat{k} \\
        &= 2(\delta\hat{\omega}+\delta\hat{k})
        +2\delta\hat{\omega}\delta\hat{k}
        +4\delta\hat{\omega}^{2}
        +\delta\hat{\omega}^{2}\delta\hat{k} + \delta \hat{\omega}^{3}
    \end{aligned}
\end{equation}

\begin{equation}
    \begin{aligned}
        C\hat{k}^{2}Z
        &= C(1+2\delta\hat{k}+\delta\hat{k}^{2})Z \\
        &= 2C(\delta\hat{\omega}+\delta\hat{k})
        +(4C)\delta\hat{\omega}^{2} \\
        &+(6C)\delta\hat{\omega}\delta\hat{k}
        +(4C)\delta\hat{k}^{2}
        +\mathcal{O}(\hat{B}_{\perp}^{8})
    \end{aligned}
\end{equation}

\begin{equation}
    \begin{aligned}
        -B\hat{\omega}^{2}Y
        &= -B(1+2\delta\hat{\omega}+\delta\hat{\omega}^{2})Y \\
        &= -2B(\delta\hat{\omega}+\delta\hat{k})
        -(4B)\delta\hat{\omega}^{2} \\
        &-(6B)\delta\hat{\omega}\delta\hat{k}
        -(4B)\delta\hat{k}^{2}
        +\mathcal{O}(\hat{B}_{\perp}^{8})
    \end{aligned}
\end{equation}

\begin{equation}
    \begin{aligned}
        (AB-CD)\hat{k}^{2}Y
        &= (AB-CD)(1+2\delta\hat{k}+\delta\hat{k}^{2})Y \\
        &= 2(AB-CD)(\delta\hat{\omega}+\delta\hat{k})\\
        &+6(AB-CD)\delta\hat{\omega}\delta\hat{k} \\
        &+8(AB-CD)\delta\hat{k}^{2}
        +\mathcal{O}(\hat{B}_{\perp}^{8})
    \end{aligned}
\end{equation}



\subsection{Small-$\tilde{\theta}$ regime: $\tilde{\theta}\approx0$}
We do two different expansions to cover the broad range of k: one is the range where the peak of the growth rate exists, and the other is the regime where the real and imaginary parts of $\hat{\omega}$ are comparable. First, variables in the regime where the peak of the growth rate exists are as follows:
\begin{equation}
\begin{aligned}
    &\hat{\omega} = \delta{\hat{\omega}} \\
    &\hat{k} = 2 + \delta{\hat{k}}
\end{aligned}
\end{equation}
The ordering assumptions are as follows:
\begin{equation}
\begin{aligned}
    &\hat{B}_{\perp}^2 \sim A(=\tilde{\theta}^2) \sim C \sim D \sim \mathcal{O}(\hat{B}_{\perp}^2) \\
    &B \sim \mathcal{O}(\hat{B}_{\perp}^4) \\
    &\delta{\hat{\omega}} \sim \delta{\hat{k}} \sim \mathcal{O}(\hat{B}_{\perp}^{2/3})
\end{aligned}
\end{equation}
Then,
\begin{equation}
\begin{aligned}
    V &= \hat{\omega}^2 - A \hat{k}^2 \\
    &= \delta{\hat{\omega}}^2 -A(2+\delta{\hat{k}})^2 \\
    &= \delta{\hat{\omega}^2}-4A-4A\delta{\hat{k}}-A\delta{\hat{k}^2} \\
    &\sim \delta{\hat{\omega}}^2 + \mathcal{O}(\hat{B}_{\perp}^2)
\end{aligned}
\end{equation}

\begin{equation}
\begin{aligned}
    W &= \hat{\omega}-\hat{k} = \delta{\hat{\omega}}-2-\delta{\hat{k}} \\
    & \sim -2 + \mathcal{O}(\hat{B}_{\perp}^{2/3})
\end{aligned}
\end{equation}

\begin{equation}
\begin{aligned}
    X &= (\hat{\omega}+\hat{k})^2 -4 \\
    &= (\delta{\hat{\omega}}+2+\delta{\hat{k}})^2 -4 \\
    &= 4(\delta{\hat{\omega}}+\delta{\hat{k}}) + (\delta{\hat{\omega}} + \delta{\hat{k}})^2 \\
    & \sim 4(\delta{\hat{\omega}}+\delta{\hat{k}}) + \mathcal{O}(\hat{B}_{\perp}^{4/3})
\end{aligned}
\end{equation}

\begin{equation}
\begin{aligned}
    Y &= (\hat{k}^2+1)\hat{\omega} + \hat{k}(\hat{k^2}-3) \\
    &= 2 + 9 \delta{\hat{k}} + 5 \delta{\hat{\omega}} + 6 \delta{\hat{k}}^2 + 4\delta{\hat{\omega}}\delta{\hat{k}} + \delta{\hat{\omega}} \delta{\hat{k}}^2 + \delta{\hat{k}}^3 \\
    &\sim 2 + \mathcal{O}(\hat{B}_{\perp}^{2/3})
\end{aligned}
\end{equation}

\begin{equation}
\begin{aligned}
    Z &= \hat{\omega}^3 + \hat{\omega}^2 \hat{k} -3\hat{\omega} + \hat{k} \\
    &=2 + \delta{\hat{k}} - 3 \delta{\hat{\omega}}+2 \delta{\hat{\omega}^2} + \delta{\hat{k}} \delta{\hat{\omega}^2} + \delta{\hat{\omega}}^3 \\
    &\sim 2 + \mathcal{O}(\hat{B}_{\perp}^{2/3})
\end{aligned}
\end{equation}


\begin{equation}
\begin{aligned}
    C\hat{k}^2 Z &\sim C(4 + 4\delta{\hat{k}}+\delta{\hat{k}^2})(2+\mathcal{O}(\hat{B}_{\perp}^{{2/3}})) \\
    & \sim 8C + \mathcal{O}(\hat{B}_{\perp}^{8/3})
\end{aligned}
\end{equation}

\begin{equation}
\begin{aligned}
    -B \hat{\omega}^2 Y &\sim \mathcal{O}(\hat{B}_{\perp}^4) \cdot \delta{\hat{\omega}^2} \cdot (2 + \mathcal{O}(\hat{B}_{\perp}^{2/3})) \\
    &\sim \mathcal{O}(\hat{B}_{\perp}^{16/3})
\end{aligned}
\end{equation}

\begin{equation}
\begin{aligned}
    (AB-CD)\hat{k}^2 Y &\sim (AB-CD)(4+\mathcal{O}(\hat{B}_{\perp}^{2/3}))(2 + \mathcal{O}(\hat{B}_{\perp}^{2/3})) \\
    &\sim \mathcal{O}(\hat{B}_{\perp}^4)
\end{aligned}
\end{equation}


Second, to derive the growth rate in the range where the real and imaginary parts of $\hat{\omega}$ are comparable, we again expand Equation~(\ref{DispersionRelation}) about the point $(0,2)$. Variables in this range are as follows: 
\begin{equation}
\begin{aligned}
    &\hat{\omega} = \delta{\hat{\omega}} \\
    &\hat{k} = 2 + \delta{\hat{k}}
\end{aligned}
\end{equation}
but now impose a different ordering:
\begin{equation}
\begin{aligned}
    &\hat{B}_{\perp}^2 \sim A(=\tilde{\theta}^2) \sim C \sim D \sim \mathcal{O}(\hat{B}_{\perp}^2) \\
    &B \sim \mathcal{O}(\hat{B}_{\perp}^4) \\
    &\delta{\hat{\omega}} \sim \mathcal{O}(\hat{B}_{\perp}) \\
    &\delta{\hat{k}} \sim \mathcal{O}(1)
\end{aligned}
\end{equation}
Then,
\begin{equation}
\begin{aligned}
    V &= \hat{\omega}^2 - A \hat{k}^2 \\
    &\sim \delta{\hat{\omega}}^2 - A(2 + \delta{\hat{k}})^2
\end{aligned}
\end{equation}

\begin{equation}
\begin{aligned}
    W &= \hat{\omega} - \hat{k} \\
    &\sim - (2 + \delta{\hat{k}}) + \delta{\hat{\omega}}
\end{aligned}
\end{equation}

\begin{equation}
    \begin{aligned}
        X &= (\hat{\omega} + \hat{k})^2 - 4 \\
        &= (2 + \delta{\hat{\omega}}+\delta{\hat{k}})^2 -4 \\
        &= (2+\delta{\hat{k}})^2 -4 +2(2 + \delta{\hat{k}})\delta{\hat{\omega}} + \delta{\hat{\omega}}^2 \\
        &\sim \delta{\hat{k}}(4 + \delta{\hat{k}})+ \mathcal{O}(\hat{B}_{\perp})
    \end{aligned}
\end{equation}

\begin{equation}
    \begin{aligned}
        Y &= (\hat{k}^2 + 1)\hat{\omega} + \hat{k} (\hat{k}^2 -3) \\
        & \sim (2 + \delta{\hat{k}})[(2 + \delta{\hat{k}})^2-3] + \mathcal{O}(\hat{B}_{\perp})
    \end{aligned}
\end{equation}

\begin{equation}
    \begin{aligned}
        Z &\sim 2 + \delta{\hat{k}} + \mathcal{O}(\hat{B}_{\perp})
    \end{aligned}
\end{equation}

\begin{equation}
    \begin{aligned}
        C \hat{k}^2 Z \sim C(2 + \delta{\hat{k}})^3 + \mathcal{O}(\hat{B}_{\perp}^{3})
    \end{aligned}
\end{equation}

\begin{equation}
    -B\hat{\omega}^2 Y \sim \mathcal{O}(\hat{B}_{\perp}^6)
\end{equation}

\begin{equation}
    (AB-CD)\hat{k}^2 Y = \mathcal{O}(\hat{B}_{\perp}^{4})
\end{equation}

Then, LHS and RHS are as follows:

\begin{equation}
\begin{aligned}
        LHS &= VWX \\
        &\sim -(2 + \delta{\hat{k}})\delta{\hat{k}}(4 + \delta{\hat{k}})\{\delta{\hat{\omega}^2} - A(2 + \delta{\hat{k}})^2\} + \mathcal{O}(\hat{B}_{\perp}^{3})
\end{aligned}
\label{PDI3_LHS}
\end{equation}

\begin{equation}
\begin{aligned}
        RHS &\sim C(2 + \delta{\hat{k}})^3 + \mathcal{O}(\hat{B}_{\perp}^{3})
\end{aligned}
\label{PDI3_RHS}
\end{equation}

Equating (\ref{PDI3_LHS}) and (\ref{PDI3_RHS}) in the lowest order, we
obtain
\begin{equation}
\begin{aligned}
    \delta{\hat{\omega}^2} \delta{\hat{k}}(4 + \delta{\hat{k}}) + (2 + \delta{\hat{k}})^2 [C - A \delta{\hat{k}}(4 + \delta{\hat{k}})] = 0
\end{aligned}
\end{equation}
which has the solution 
\begin{equation}
    \hat{\gamma}(\delta{\hat{k}}) = (2 + \delta{\hat{k}})\sqrt{\frac{C}{\delta{\hat{k}}(4 + \delta{\hat{k}})}-A}
    \label{gamma_notMaximum_small-theta}
\end{equation}

\begin{figure}[H]
\centering
\includegraphics[width=\columnwidth]{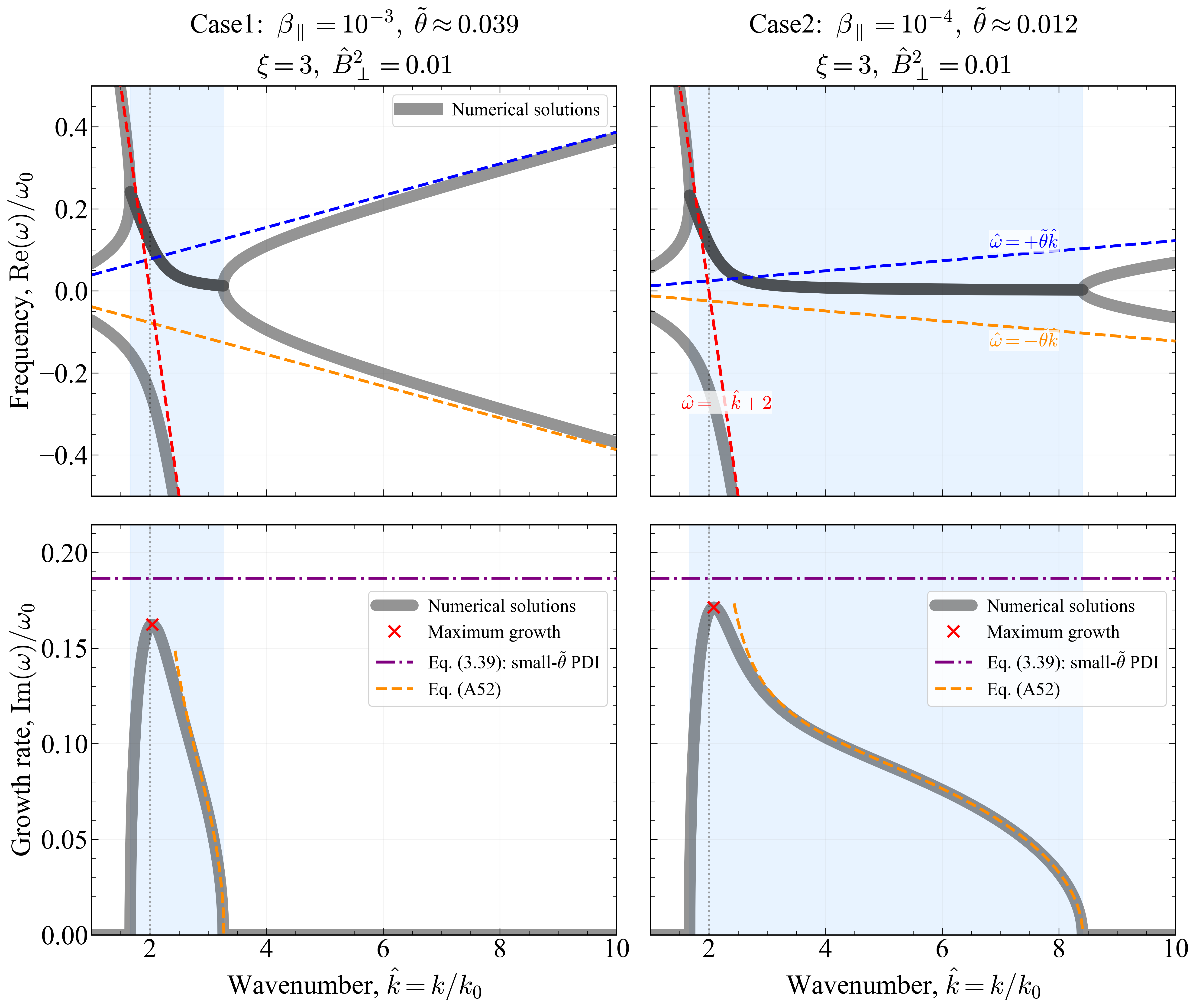}
\caption{
\modhs{Comparison of the numerical solutions of the dispersion relation,
Equation~(\ref{DispersionRelation}), with the analytical growth rates in the
small-$\tilde{\theta}$ regime.
The left and right columns correspond to
$(\beta_{\parallel},\xi,\hat{B}_{\perp}^{2})
=(10^{-3},3,0.01)$
($\tilde{\theta}\approx0.039$)
and
$(10^{-4},3,0.01)$
($\tilde{\theta}\approx0.012$),
respectively. Both columns cover the range $1 \leq \hat{k} \leq 10$. 
The figure format is identical to that of Figure~\ref{fig:Beat_Searching}.
In lower panels, the purple dash-dotted horizontal lines show the analytical maximum
growth rate given by Equation~(\ref{small_theta_PDI}), while the orange dashed curves show
the $\hat{k}$-dependent growth rate given by Equation~(\ref{gamma_notMaximum_small-theta}).
}
}
\label{fig8}
\end{figure}

\modhs{
To assess the validity of Equation~(\ref{gamma_notMaximum_small-theta}),
Figure~\ref{fig8} compares the analytical growth rates given by
Equations~(\ref{small_theta_PDI}) and
(\ref{gamma_notMaximum_small-theta}) with numerical solutions of the
dispersion relation (\ref{DispersionRelation}) for two representative
cases in the small-$\tilde{\theta}$ regime.
In both cases, Equation~(\ref{gamma_notMaximum_small-theta}) reproduces
the numerical growth-rate curve well on the $\hat{k}>2$ side away from
the peak near $\hat{k}=2$, even though
$\tilde{\theta}$ decreases.
This behavior is consistent with the ordering
$\delta\hat{k}\sim\mathcal{O}(1)$ assumed in deriving
Equation~(\ref{gamma_notMaximum_small-theta}).
In the near-peak region, Equation~(\ref{small_theta_PDI}) also reproduces the numerical maximum growth
rate around $\hat{k}=2$.
Thus, Equations~(\ref{small_theta_PDI}) and
(\ref{gamma_notMaximum_small-theta}) successfully reproduce the numerical
growth rate in the near-peak and outer regions, respectively, and therefore
provide complementary descriptions of the growth rate in the small-$\tilde{\theta}$ regime.
}

\modhs{
\section{RESTORING FORCES OF THE ALFV\'EN WAVE AND THE SOUND WAVE MODIFIED BY TEMPERATURE ANISOTROPY AND THE PUMP WAVE}
\label{app:restoring_force}

The effect of temperature anisotropy and the pump wave on the Alfv\'en speed can be understood more clearly by rewriting Equation~(\ref{eq:vA_tilde}) as follows:
\begin{equation}
    \begin{aligned}
        \tilde{v}_{a}^{2}
        &=
        \frac{B_{0}^{2}}{4\pi\rho_{0}}
        \left[
        1+
        \frac{\beta_{\parallel}(\xi-1)}
        {2(1+\hat{B}_{\perp}^{2})}
        \right]
        \\
        &=
        \frac{B_{0}^{2}}{4\pi\rho_{0}}
        +
        \frac{B_{0}^{2}}{4\pi\rho_{0}}
        \frac{1}{2}
        \frac{8\pi p_{\parallel0}}{B_{0}^{2}}
        \frac{\xi-1}{1+\hat{B}_{\perp}^{2}}
        \\
        &=
        \frac{1}{\rho_{0}}
        \left(
        \frac{B_{0}^{2}}{4\pi}
        +
        \frac{p_{\perp0}-p_{\parallel0}}
        {1+\hat{B}_{\perp}^{2}}
        \right)
        \\
        &=
        \frac{1}{\rho_{0}(1+\hat{B}_{\perp}^{2})}
        \left(
        \frac{B^{2}}{4\pi}
        +p_{\perp0}-p_{\parallel0}
        \right)
        \\
        &=
        \frac{\mathcal{C}_{\rm tension}}{\rho_{0}}
        \frac{B_{0}^{2}}{B^{2}},
    \end{aligned}
    \label{eq:appendix_va_tension}
\end{equation}
where
\begin{equation}
    \mathcal{C}_{\rm tension}
    \equiv
    \frac{B^{2}}{4\pi}
    +p_{\perp0}-p_{\parallel0}
\end{equation}
denotes the effective magnetic-tension coefficient. In the CGL momentum equation, the corresponding field-line tension force can be written as
\begin{equation}
    \boldsymbol{f}_{\rm tension}
    =
    \mathcal{C}_{\rm tension}
    (\hat{\boldsymbol{b}}\cdot\boldsymbol{\nabla})\hat{\boldsymbol{b}},
\end{equation}
where $\hat{\boldsymbol{b}}=\boldsymbol{B}/B$ \citep{Parker1958, Hunana2019Part1}.
For a uniform, nonrelativistic CGL plasma with zero background flow, a long-wavelength, nondispersive transverse Alfv\'enic perturbation propagating along the magnetic field, the linearized equation for the transverse displacement $\boldsymbol{\zeta}_{\perp}$ takes the form
\begin{equation}
    \rho_{0}
    \frac{\partial^{2}\boldsymbol{\zeta}_{\perp}}{\partial t^{2}}
    =
    \mathcal{C}_{\rm tension}
    \frac{\partial^{2}\boldsymbol{\zeta}_{\perp}}{\partial s^{2}},
\end{equation}
where $s$ denotes the coordinate along the local magnetic field. Therefore, the corresponding field-aligned Alfv\'enic phase speed and dispersion relation are
\begin{equation}
    \begin{aligned}
        v_{\rm tension}^{2}
        &=
        \frac{\mathcal{C}_{\rm tension}}{\rho_{0}},
        \\
        \omega^{2}
        &=
        v_{\rm tension}^{2}k_{\parallel}^{2},
    \end{aligned}
    \label{eq:appendix_field_aligned_alfven}
\end{equation}
where $k_{\parallel}$ denotes the component of the wave vector along the magnetic field.

Equation~(\ref{eq:appendix_va_tension}) differs from this field-aligned expression by the factor $B_{0}^{2}/B^{2}$. This factor arises from the angle between the local total magnetic field and the propagation direction, i.e., the $z$ direction. Because of the transverse magnetic field of the finite-amplitude pump wave, the local total magnetic field,
\begin{equation}
\boldsymbol{B}=B_{0}\hat{\boldsymbol{z}}+\boldsymbol{B}_{\perp},
\end{equation}
is tilted with respect to the $z$ direction. Denoting the angle between $\bm{B}$ and the propagation direction by $\alpha$, we have
\begin{equation}
    \cos\alpha
    =
    \hat{\boldsymbol{b}}\cdot\frac{\boldsymbol{k}}{k}
    =
    \hat{\boldsymbol{b}}\cdot\hat{\boldsymbol{z}}
    =
    \frac{B_{0}}{B}.
    \label{eq:appendix_alpha}
\end{equation}
Therefore, the Alfv\'enic dispersion relation along the local magnetic field can be written as
\begin{equation}
    \omega
    =
    v_{\rm tension}k_{\parallel}
    =
    v_{\rm tension}k\cos\alpha
    =
    \tilde{v}_{a}k.
\end{equation}
Thus, Equation~(\ref{eq:appendix_va_tension}) indicates that $\tilde{v}_{a}^{2}$ is related to the squared field-aligned Alfv\'enic phase speed, $v_{\rm tension}^{2}$, through the geometrical factor
\begin{equation}
    \frac{B_{0}^{2}}{B^{2}}
    =
    \cos^{2}\alpha.
\end{equation}
Equivalently, $\tilde{v}_{a}=v_{\rm tension}\cos\alpha$ represents the effective Alfv\'enic phase speed defined with respect to the $z$-directed wavenumber.

Similarly, the effect of temperature anisotropy and the pump wave on the sound-like phase speed can be understood by rewriting Equation~(\ref{eq:cs_tilde}) as
\begin{equation}
    \begin{aligned}
        \tilde{c}_{s}^{2}
        &=
        \frac{B_{0}^{2}}{4\pi\rho_{0}}
        \frac{\beta_{\parallel}
        (3+\hat{B}_{\perp}^{2}\xi)}
        {2(1+\hat{B}_{\perp}^{2})}
        \\
        &=
        \frac{B_{0}^{2}}{4\pi\rho_{0}}
        \frac{1}{2}
        \frac{8\pi p_{\parallel0}}{B_{0}^{2}}
        \frac{3+\hat{B}_{\perp}^{2}\xi}
        {1+\hat{B}_{\perp}^{2}}
        \\
        &=
        \frac{1}{\rho_{0}(1+\hat{B}_{\perp}^{2})}
        \left(
        3p_{\parallel0}
        +\hat{B}_{\perp}^{2}p_{\perp0}
        \right)
        \\
        &=
        \frac{1}{\rho_{0}}
        \left(
        3p_{\parallel0}
        +\hat{B}_{\perp}^{2}p_{\perp0}
        \right)
        \frac{B_{0}^{2}}{B^{2}}
        \\
        &=
        \frac{\mathcal{C}_{\rm compress}}{\rho_{0}}
        \frac{B_{0}^{2}}{B^{2}},
    \end{aligned}
    \label{eq:appendix_cs_compress}
\end{equation}
where
\begin{equation}
    \mathcal{C}_{\rm compress}
    \equiv
    3p_{\parallel0}
    +
    \hat{B}_{\perp}^{2}p_{\perp0}
\end{equation}
denotes the effective compressive restoring coefficient.

Before considering the finite-amplitude pump-wave case, it is useful to examine the limit $B_{\perp}=0$. In this limit, $B=B_{0}$, the geometrical factor $B_{0}^{2}/B^{2}$ becomes unity, and Equation~(\ref{eq:appendix_cs_compress}) reduces to
\begin{equation}
    c_{{\rm s,CGL},\parallel}^{2}
    =
    \frac{3p_{\parallel0}}{\rho_{0}},
    \label{eq:appendix_standard_cgl_sound}
\end{equation}
which is the standard CGL sound speed for propagation along the magnetic field \citep{Hunana2019Part1}. This result follows directly from the parallel double-adiabatic response in the absence of magnetic-field perturbations,
\begin{equation}
    \delta p_{\parallel}
    =
    3p_{\parallel0}
    \frac{\delta\rho}{\rho_{0}}.
\end{equation}

When the finite-amplitude pump wave is present, $\boldsymbol{B}=B_{0}\hat{\boldsymbol{z}}+\boldsymbol{B}_{\perp}$, the pressure tensor is defined with respect to the local magnetic-field direction, whereas the compressive perturbation considered here propagates in the $z$ direction. Using
\begin{equation}
    \cos^{2}\alpha
    =
    \frac{1}{1+\hat{B}_{\perp}^{2}},
    \qquad
    \sin^{2}\alpha
    =
    \frac{\hat{B}_{\perp}^{2}}
    {1+\hat{B}_{\perp}^{2}},
\end{equation}
Equation~(\ref{eq:appendix_cs_compress}) can equivalently be written as
\begin{equation}
    \tilde{c}_{s}^{2}
    =
    \frac{1}{\rho_{0}}
    \left(
    3p_{\parallel0}\cos^{2}\alpha
    +
    p_{\perp0}\sin^{2}\alpha
    \right).
\label{Two_term_Origin}
\end{equation}
The $zz$ component of the gyrotropic pressure tensor is
\begin{equation}
    \begin{aligned}
        P_{zz}
        &=
        p_{\perp}
        +
        (p_{\parallel}-p_{\perp})b_{z}^{2}
        \\
        &=
        p_{\parallel}\cos^{2}\alpha
        +
        p_{\perp}\sin^{2}\alpha
        \\
        &=
        \frac{
        p_{\parallel}
        +
        \hat{B}_{\perp}^{2}p_{\perp}
        }
        {1+\hat{B}_{\perp}^{2}}.
    \end{aligned}
    \label{eq:appendix_Pzz}
\end{equation}
Thus, neglecting the Alfv\'enic sideband perturbations associated with $\delta\bm{B}$, the corresponding perturbation is
\begin{equation}
    \delta P_{zz}
    =
    \delta p_{\parallel}\cos^{2}\alpha
    +
    \delta p_{\perp}\sin^{2}\alpha.
    \label{eq:appendix_deltaPzz}
\end{equation}
Under the same approximation, the linearized double-adiabatic equations reduce to
\begin{equation}
    \delta p_{\parallel}
    =
    3p_{\parallel0}
    \frac{\delta\rho}{\rho_{0}},
    \qquad
    \delta p_{\perp}
    =
    p_{\perp0}
    \frac{\delta\rho}{\rho_{0}}.
    \label{eq:appendix_pressure_response}
\end{equation}
Substituting Equation~(\ref{eq:appendix_pressure_response}) into Equation~(\ref{eq:appendix_deltaPzz}) gives
\begin{equation}
    \delta P_{zz}
    =
    \left(
    3p_{\parallel0}\cos^{2}\alpha
    +
    p_{\perp0}\sin^{2}\alpha
    \right)
    \frac{\delta\rho}{\rho_{0}}.
    \label{eq:appendix_deltaPzz_response}
\end{equation}
Equation~(\ref{eq:appendix_deltaPzz_response}) shows that the same combination of the parallel and perpendicular pressures that appears in the sound-like phase speed, Equation~(\ref{Two_term_Origin}), also governs the $z$-directed pressure response to a density perturbation. This makes the origin of the two pressure contributions transparent: the factors $3$ and $1$ arise from the parallel and perpendicular density responses of the double-adiabatic CGL closure, respectively, whereas the factors $\cos^{2}\alpha$ and $\sin^{2}\alpha$ arise from the projection of the gyrotropic pressure tensor onto the $z$ direction. Since the longitudinal restoring force is given by the pressure
gradient $-\partial \delta P_{zz}/\partial z$, combining the
linearized longitudinal momentum and continuity equations gives
\begin{equation}
    \omega^{2}
    =
    \frac{\delta P_{zz}}{\delta\rho}k^{2}.
\end{equation}
Therefore, using Equation~(\ref{eq:appendix_deltaPzz_response}),
the corresponding sound-like phase speed is
\begin{equation}
    \tilde{c}_{s}^{2}
    =
    \frac{1}{\rho_{0}}
    \left(
    3p_{\parallel0}\cos^{2}\alpha
    +
    p_{\perp0}\sin^{2}\alpha
    \right),
\end{equation}
which is identical to Equation~(\ref{Two_term_Origin}).

Taken together, these considerations indicate that, even in the presence of temperature anisotropy and a finite-amplitude pump wave, the Alfv\'enic restoring force retains the form of a field-line tension force, with the magnetic tension modified by the pressure-anisotropy contribution, whereas the compressive-wave restoring force remains a pressure-gradient force. Temperature anisotropy modifies the corresponding effective restoring coefficients, while the finite-amplitude pump wave additionally introduces geometrical projection factors through the tilt of the local magnetic field relative to the propagation direction.

A comparison between $\mathcal{C}_{\rm tension}$ and $\mathcal{C}_{\rm compress}$ provides a simple physical explanation for the different responses of $\tilde{v}_{a}$ and $\tilde{c}_{s}$ to temperature anisotropy. Using Equations~(\ref{eq:appendix_va_tension}) and (\ref{eq:appendix_cs_compress}), the sensitivities to the perpendicular pressure are
\begin{equation}
    \frac{\partial \tilde{v}_{a}^{2}}
    {\partial p_{\perp0}}
    =
    \frac{\cos^{2}\alpha}{\rho_{0}},
    \qquad
    \frac{\partial \tilde{c}_{s}^{2}}
    {\partial p_{\perp0}}
    =
    \frac{\sin^{2}\alpha}{\rho_{0}}.
\end{equation}
Therefore,
\begin{equation}
    \left(\frac{
    \partial\tilde{c}_{s}^{2}/\partial \xi
    }{
    \partial\tilde{v}_{a}^{2}/\partial \xi
    }=\right)\frac{
    \partial\tilde{c}_{s}^{2}/\partial p_{\perp0}
    }{
    \partial\tilde{v}_{a}^{2}/\partial p_{\perp0}
    }
    =
    \tan^{2}\alpha
    =
    \hat{B}_{\perp}^{2}.
    \label{eq:appendix_sensitivity}
\end{equation}
Thus, the perpendicular pressure enters the effective Alfv\'enic restoring force with a much larger weight than the compressive restoring force when the pump-wave amplitude is small. Perpendicular-dominated temperature anisotropy ($p_{\perp0}>p_{\parallel0}$) generally enhances the Alfv\'enic restoring force more strongly than the compressive restoring force when the pump-wave amplitude is moderately small, as is typically the case in the parameter range $\hat{B}_{\perp}^{2}\lesssim0.1$ considered here.

Therefore, for moderate pump-wave amplitudes, the squared Alfv\'en speed is generally more sensitive to variations in $p_{\perp0}$ than the squared sound speed. This asymmetric response provides a simple physical explanation for why perpendicular-dominated temperature anisotropy can reduce $\tilde{\theta}=\tilde{c}_{s}/\tilde{v}_{a}$ below unity even when $\beta_{\parallel}>1$ or $\beta>1$: $\tilde{v}_{a}$ tends to increase more strongly than $\tilde{c}_{s}$, thereby decreasing $\tilde{\theta}$.
}

\bibliography{sample701}{}
\bibliographystyle{aasjournalv7}



\end{document}